\pdfoutput=1
\documentclass[twocolumn,times]{aastex702}
\usepackage{enumitem}
\journalinfo{Accepted for publication in The Astrophysical Journal}

\begin{document}

\title{From Halos to Galaxies\@. XIV: Why Central Pure Disk Galaxies
  Survive: Halo Mass, Disk Stability, and Weak Quenching Pathways}

\shorttitle{Central Pure Disk Galaxies}
\shortauthors{Zhu, X. et al.}

\author[0000-0002-9529-1044]{Xingye Zhu}
\email{zhuxy.astro@gmail.com}
\affiliation{Department of Astronomy, School of Physics, Peking University,
  5 Yiheyuan Road, Beijing 100871, People's Republic of China}
\affiliation{Kavli Institute for Astronomy and Astrophysics, Peking University,
  5 Yiheyuan Road, Beijing 100871, People's Republic of China}

\author[0000-0003-0939-9671]{Yingjie Peng}
\email{yjpeng@pku.edu.cn}
\affiliation{Department of Astronomy, School of Physics, Peking University,
  5 Yiheyuan Road, Beijing 100871, People's Republic of China}
\affiliation{Kavli Institute for Astronomy and Astrophysics, Peking University,
  5 Yiheyuan Road, Beijing 100871, People's Republic of China}

\author[0009-0001-1564-3944]{Dingyi Zhao}
\email{zhaodingyi@pku.edu.cn}
\affiliation{Department of Astronomy, School of Physics, Peking University,
  5 Yiheyuan Road, Beijing 100871, People's Republic of China}
\affiliation{Kavli Institute for Astronomy and Astrophysics, Peking University,
  5 Yiheyuan Road, Beijing 100871, People's Republic of China}

\author[0000-0001-6947-5846]{Luis C. Ho}
\email{lho.pku@gmail.com}
\affiliation{Kavli Institute for Astronomy and Astrophysics, Peking University,
  5 Yiheyuan Road, Beijing 100871, People's Republic of China}
\affiliation{Department of Astronomy, School of Physics, Peking University,
  5 Yiheyuan Road, Beijing 100871, People's Republic of China}

\author[0000-0001-5356-2419]{Houjun Mo}
\email{hjmo@umass.edu}
\affiliation{Department of Astronomy, University of Massachusetts,
  Amherst MA 01003, USA}

\author[0000-0001-6115-0633]{Fangzhou Jiang}
\email{fangzhou.jiang@pku.edu.cn}
\affiliation{Kavli Institute for Astronomy and Astrophysics, Peking University,
  5 Yiheyuan Road, Beijing 100871, People's Republic of China}
\affiliation{Department of Astronomy, School of Physics, Peking University,
  5 Yiheyuan Road, Beijing 100871, People's Republic of China}

\author[0000-0002-7093-7355]{Alvio Renzini}
\email{alvio.renzini@oapd.inaf.it; alvio.renzini@inaf.it}
\affiliation{INAF--Osservatorio Astronomico di Padova,
  Vicolo dell'Osservatorio 5, I-35122 Padova, Italy}

\author[0000-0003-3997-4606]{Xiaohu Yang}
\email{xyang@sjtu.edu.cn}
\affiliation{Department of Astronomy, School of Physics and Astronomy,
  Shanghai Jiao Tong University, Shanghai 200240, People's Republic of China}
\affiliation{Tsung-Dao Lee Institute, and Shanghai Key Laboratory for Particle
  Physics and Cosmology, Shanghai Jiao Tong University, Shanghai 200240,
  People's Republic of China}

\author[0000-0002-3890-3729]{Qiusheng Gu}
\email{qsgu@nju.edu.cn}
\affiliation{School of Astronomy and Space Science, Nanjing University,
  Nanjing 210093, People's Republic of China}

\author[0000-0003-3564-6437]{Feng Yuan}
\email{fyuan@shao.ac.cn}
\affiliation{Center for Astronomy and Astrophysics and Department of Physics,
  Fudan University, Shanghai 200438, People's Republic of China}

\author[0000-0002-5458-4254]{Xi Kang}
\email{kangxi@zju.edu.cn}
\affiliation{Institute for Astronomy the School of Physics, Zhejiang
University, 38 Zheda Road, Hangzhou, 310027, Zhejiang, People's Republic of China}

\author[0009-0002-8051-1056]{Hao Fu}
\email{haofu@fudan.edu.cn}
\affiliation{Center for Astronomy and Astrophysics and Department of Physics, Fudan University, Shanghai, 200438, People's Republic of China}

\author[0000-0002-3775-0484]{Kai Wang}
\email{wkcosmology@gmail.com}
\affiliation{Kavli Institute for Astronomy and Astrophysics, Peking University,
  5 Yiheyuan Road, Beijing 100871, People's Republic of China}
\affiliation{Institute for Computational Cosmology, Department of
Physics, Durham University, South Road, Durham DH1 3LE, UK}
\affiliation{Centre for Extragalactic Astronomy, Department of Physics,
Durham University, South Road, Durham DH1 3LE, UK}

\author[0000-0003-1385-7591]{Song Huang}
\email{shuang@tsinghua.edu.cn}
\affiliation{Department of Astronomy, Tsinghua University, Beijing
100084, People's Republic of China}

\author[0000-0003-2504-3835]{Peng Wang}
\email{pwang@shao.ac.cn}
\affiliation{Shanghai Astronomical Observatory, Nandan Road 80, Shanghai
200030, People's Republic of China}

\author[0000-0002-6961-6378]{Jing Dou}
\email{doujing@nao.cas.cn}
\affiliation{National Astronomical Observatories, Chinese Academy of
Sciences, Beijing 100101, People's Republic of China}

\author[0000-0002-0182-1973]{Zeyu Gao}
\email{zygao@stu.pku.edu.cn}
\affiliation{Department of Astronomy, School of Physics, Peking University,
  5 Yiheyuan Road, Beijing 100871, People's Republic of China}
\affiliation{Kavli Institute for Astronomy and Astrophysics, Peking University,
  5 Yiheyuan Road, Beijing 100871, People's Republic of China}

\author{Yukun Liu}
\email{2501110276@stu.pku.edu.cn}
\affiliation{Department of Astronomy, School of Physics, Peking University,
  5 Yiheyuan Road, Beijing 100871, People's Republic of China}
\affiliation{Kavli Institute for Astronomy and Astrophysics, Peking University,
  5 Yiheyuan Road, Beijing 100871, People's Republic of China}

\author[0000-0002-4985-3819]{Roberto Maiolino}
\email{r.maiolino@mrao.cam.ac.uk}
\affiliation{Cavendish Laboratory, University of Cambridge,
  19 J.J. Thomson Avenue, Cambridge, CB3 0HE, UK}
\affiliation{Kavli Institute for Cosmology, University of Cambridge,
  Madingley Road, Cambridge, CB3 0HA, UK}
\affiliation{Department of Physics and Astronomy, University College London,
  Gower Street, London WC1E 6BT, UK}

\author{Canpo Su}
\email{2401110281@stu.pku.edu.cn}
\affiliation{Department of Astronomy, School of Physics, Peking University,
  5 Yiheyuan Road, Beijing 100871, People's Republic of China}
\affiliation{Kavli Institute for Astronomy and Astrophysics, Peking University,
  5 Yiheyuan Road, Beijing 100871, People's Republic of China}

\author[0000-0002-6137-6007]{Bitao Wang}
\email{bitao.wang@hnu.edu.cn}
\affiliation{School of Physics and Electronics, Hunan University,
Changsha 410082, People's Republic of China}

\author[0000-0002-8429-7088]{Yu-Chen Wang}
\email{ycwang-astro@stu.pku.edu.cn}
\affiliation{Department of Astronomy, School of Physics, Peking University,
  5 Yiheyuan Road, Beijing 100871, People's Republic of China}
\affiliation{Kavli Institute for Astronomy and Astrophysics, Peking University,
  5 Yiheyuan Road, Beijing 100871, People's Republic of China}

\author{Bingxiao Xu}
\email{bxu6@pku.edu.cn}
\affiliation{Kavli Institute for Astronomy and Astrophysics, Peking University,
  5 Yiheyuan Road, Beijing 100871, People's Republic of China}

\author[0009-0000-3647-6527]{Kunyao Zhao}
\email{2401110289@stu.pku.edu.cn}
\affiliation{Department of Astronomy, School of Physics, Peking University,
  5 Yiheyuan Road, Beijing 100871, People's Republic of China}
\affiliation{Kavli Institute for Astronomy and Astrophysics, Peking University,
  5 Yiheyuan Road, Beijing 100871, People's Republic of China}

\correspondingauthor{Yingjie Peng}
\email{yjpeng@pku.edu.cn}

\begin{abstract}

Pure disk (bulgeless) galaxies are structurally extreme systems whose
  origin remains unclear in hierarchical galaxy formation.  We
  investigate central pure disk galaxies in the local Universe using
  Sloan Digital Sky Survey data  and improved machine learning
  halo mass estimates that are consistent with the distinct
  stellar-to-halo mass relations of star-forming and quiescent central
  galaxies independently established by weak gravitational lensing.
  Defining pure disks operationally by a bulge-to-total
  stellar mass ratio $B/T < 0.1$, we find that pure disk galaxies
  constitute $\sim14.2\%$ of central galaxies with $M_* >
  10^{9.5}\,\mathrm{M}_{\odot}$, and are overwhelmingly star-forming,
  with only $\sim 3\%$ being quenched. They lie on the star-forming main
  sequence and follow the same stellar-to-halo mass relation as the
  general population of star-forming central galaxies, showing no excess
  in baryon-conversion efficiency. However, their survival depends
  strongly on halo mass and stellar-to-halo mass ratio.  Only $2.2\%$ of
  central pure disks reside in halos above $M_\mathrm{h} \sim
  10^{12.1}\,\mathrm{M}_{\odot}$, and their fraction among star-forming
  centrals falls below $4\%$ above this scale or
  $M_*/M_\mathrm{h}\gtrsim10^{-1.4}$, close to the characteristic scales
  predicted for hot-halo formation and global disk
  instability.  At fixed stellar or halo mass, their fraction depends
  only weakly on local environment.  We conclude that central pure disks
  do not represent a distinct mode of galaxy formation in terms of star
  formation or baryon-conversion efficiency, but instead form the
  bulgeless survival tail of the central star-forming population:
  systems that avoided efficient bulge growth and remain difficult to
  quench because bulge-related and environmental quenching pathways are
  weak at certain halo conditions.

\end{abstract}

\section{Introduction}\label{sec:intro}

Galaxies in the $\Lambda$CDM cosmology are believed to form
hierarchically. The assembly of dark matter halos and the galaxies
within them leaves imprints of their history on their structures and
morphologies \citep[e.g.][]{steinmetz2002HierarchicalOriginGalaxy,
mo2010GalaxyFormationEvolution,wang2023LateformedHaloesPrefer}.  Along
the sequence from bulge-dominated to disk-dominated systems, pure disk
galaxies (bulgeless galaxies) represent the most extreme end, with
little or no bulge component. Observationally, pure disk galaxies are
not rare; they constitute a significant fraction of the galaxy
population, especially at low and intermediate stellar masses $M_*
\lesssim 10^{10} \mathrm{M}_{\odot}$
\citep{fisher2011DEMOGRAPHICSBULGETYPES}.  The vicinity of our local
Universe is known to host several massive pure disk galaxies
\citep{kormendy2010BulgelessGiantGalaxies,
peebles2010NearbyGalaxiesPointers}. Some studies suggest that the Milky
Way itself might be a pure disk without a prominent classical bulge
\citep{shen2010OurMilkyWay, bland-hawthorn2016GalaxyContextStructural}.

Theoretical models and simulations of galaxy formation indicate that pure disk
galaxies can form under specific conditions
\citep{robertson2004DiskGalaxyFormation,
dutton2009OriginExponentialGalaxy}. However, their high abundance
remains difficult to explain, given that massive galaxies are expected
to grow hierarchically and undergo major mergers that disrupt disks and
produce substantial bulges
\citep[e.g.][]{peebles2020FormationLargeNearby,
haslbauer2022HighFractionThin}.
The issue of massive pure disk galaxies
has already triggered cosmological concerns, such as the proposal that
non-Gaussian initial conditions might help explain their formation
\citep{peebles2020FormationLargeNearby}. Additionally,
recent simulation studies further suggest that the settling of a stable,
thin disk may require a sufficiently concentrated central potential,
which is often associated with a compact bulge or spheroidal component
\citep{hopkins2023WhatCausesFormation, semenov2024FormationGalacticDisks, semenov2026HowDiskGalaxies}.
Therefore, the existence of pure disk galaxies provides a test
not only of the hierarchical assembly of galaxies, but also
of how cold baryons settle into rotationally supported
disks.

Pure disk galaxies are also special cases in the context of feedback
processes from central supermassive black holes.  Observationally, bulge
mass is found to be closely correlated with the mass of the supermassive
black hole \citep{kormendy2013CoevolutionNotSupermassive}.  A bulgeless
galaxy, if it follows the same correlation, would therefore be expected
to host a relatively low-mass central black hole, or possibly no massive
black hole at all, although possible deviations from this expectation
have been reported \citep[e.g.,][]{simmons2013GalaxyZooBulgeless}.  This
places a tight constraint on the integrated feedback effect from black
holes throughout its history of mass growth
\citep{bluck2014BulgeMassKing, piotrowska2022QuenchingStarFormation,
wang2024BlackHolesRegulate}.  Consequently, studying pure disk galaxies
allows us to examine a sample that is largely free of, or has
experienced minimal, integrated active galactic nucleus (AGN) feedback
\citep{croton2006ManyLivesActive,
fabian2012ObservationalEvidenceActive}.

Observationally, galaxy bulges are commonly divided into classical
bulges and pseudobulges
\citep[e.g.][]{kormendy2004SecularEvolutionFormation}. The two classes
differ systematically in their structural, kinematic, and
stellar-population properties and occupy different scaling relations.
Classical bulges resemble elliptical galaxies and are generally
associated with externally driven or otherwise violent formation
pathways, including major and minor mergers. Pseudobulges, by contrast,
are more commonly linked to the secular evolution of disks, particularly
bar-driven instabilities and the redistribution of disk material
\citep[e.g.][]{drory2007ConnectionBulgeProperties,
gadotti2009StructuralPropertiesPseudobulges,
hu2024ResolvedPropertiesClassical}.  In this work, we select pure disk
galaxies by limiting the prominence of \textit{both} types of bulges.
This choice is motivated by both practical and physical considerations.
As discussed below in Sec.~\ref{sec:selection}, the imaging data used
here do not allow the two bulge types to be reliably distinguished.
Indeed, previous studies have shown that classical
bulges and pseudobulges can occupy overlapping ranges of
bulge-to-total ratio \citep{gao2020CarnegieIrvineGalaxySurvey,
gao2022CarnegieIrvineGalaxySurvey}.
Selecting galaxies with little contribution from either type
of bulge provides a relatively clean sample in which both externally
driven bulge growth, such as that induced by mergers, and internally
driven bulge growth, such as that associated with disk instabilities,
are expected to have been limited. Bulge-related processes, including
the cumulative effects of AGN feedback, are also expected to be
comparatively weak. Such systems therefore provide a useful testbed for
examining the basic conditions required for disk formation and survival
before the additional processes associated with substantial bulge growth
become important.

Pure disk galaxies thus serve as intriguing laboratories for
testing models of galaxy formation and evolution. In this study, we aim
to investigate observed pure disk galaxies statistically and
comprehensively.
We examine their star-formation activity, halo
properties, and environments, with a particular focus on the importance
of the dark matter halo in regulating their growth and the survival of
their distinct morphology \citep{wechsler2018ConnectionGalaxiesTheir,
wang2025TestingGalaxyFormation}.  We focus on central pure disk galaxies
at low redshifts, selected from the Sloan Digital Sky Survey
\citep[SDSS,][]{abazajian2009SeventhDataRelease}.
In this work, we operationally define ``pure disk
galaxies'' as disk-dominated systems with a bulge-to-total
stellar mass ratio $B/T < 0.1$, selecting galaxies with at most
weak fitted bulges. Throughout the paper, the term ``pure disk
galaxies'' refers to this observationally defined population.
We focus on central
galaxies in galaxy groups to minimize environmental effects, since they
are less influenced by external processes than satellites
\citep{peng2012MassEnvironmentDrivers}.  For the dark matter halo masses
of the galaxy groups, we utilize improved estimates based on a
machine-learning method that better recovers the distinct
stellar-to-halo mass relations of groups with star-forming and passive
centrals, as inferred from weak-lensing measurements
\citep{zhao2025HalosGalaxiesVI}.  This improvement proves crucial for
understanding the halo-mass dependence of pure disk survival.

The layout of this paper is as follows.  In Section~\ref{sec:data}, we
describe the dataset used in this work, constructed from the Sloan
Digital Sky Survey and several value-added catalogs.  The main results
are presented in Section~\ref{sec:results}, including the star-formation
activity, the halo properties and the environments of central pure disk
galaxies.
We then discuss the implications of our results
for the formation and evolution of galaxies in Section~\ref{sec:dis}, and
summarize our results in Section~\ref{sec:con}.  Throughout this paper,
we use the $\Lambda$CDM cosmology from Planck 2013
\citep{planckcollaboration2014Planck2013Results}, with parameters of
$H_0= 67.3\ \mathrm{km\ s^{-1}\ Mpc^{-1}}$,
$\Omega_\mathrm{\Lambda}=0.685$, $\Omega_\mathrm{m}=0.315$,
$\Omega_\mathrm{b}=0.0487$, $\sigma_8=0.829$, and $n_\mathrm{s}=0.960$,
which is consistent with the cosmology used in training the machine
learning halo mass estimation method in \citet{zhao2025HalosGalaxiesVI}.

\section{Data and Sample Definition}\label{sec:data}

\subsection{The Sloan Digital Sky Survey}\label{sec:sdss}

The parent galaxy sample used in this work is drawn from the
spectroscopic survey of the SDSS Data Release
7 main galaxy sample \citep{abazajian2009SeventhDataRelease}. We select
galaxies in the redshift range of $0.02 < z < 0.085$ for completeness.
We adopt the stellar mass ($M_*$) and star formation rate (SFR) from the
widely used MPA-JHU catalog \citep{kauffmann2003StellarMassesStar,
brinchmann2004PhysicalPropertiesStarforming, salim2007UVStarFormation}.
The Kroupa initial mass function is adopted
\citep{kroupa2001VariationInitialMass}.

In addition to the stellar mass and SFR measurements from MPA-JHU, we
also tested the corresponding values from GSWLC
\citep{salim2016GALEXSDSSWISE, salim2018DustAttenuationCurves}, where
the physical properties are obtained using multi-band photometry from
ultraviolet to mid-infrared. We repeated the same analysis with the
GSWLC catalog and arrived at qualitatively consistent conclusions.
The figures are therefore not shown here.

The galaxies in SDSS are identified as members of galaxy groups
\citep{yang2007GalaxyGroupsSDSS}. The widely used group catalog is
constructed from the New York University Value-Added Galaxy Catalog
\citep{blanton2005NewYorkUniversity}, using an iterative halo-based
group finder. We use the group catalog based on Sample I with
\texttt{model} magnitudes. In this
paper, we focus only on the central galaxies in each group.
A galaxy is classified as a ``central'' galaxy
if it has the largest stellar mass (according to the MPA-JHU catalog)
within its group; otherwise, it is referred to as a ``satellite''.

It is well established that galaxies form and evolve
within dark matter
halos. Halo properties, especially halo mass, play a critical role in
regulating galaxy formation and evolution
\citep{wechsler2018ConnectionGalaxiesTheir, dou2025CriticalRoleDark}.  However, accurately
estimating halo masses for large samples of galaxies is challenging
\citep{zhao2026ReconstructingProjectedDark}, as
dark halos are intrinsically unobservable.  Based on the group catalog,
we use a new estimation of the dark matter halo mass ($M_\mathrm{h}$) of
galaxy groups \citep{zhao2025HalosGalaxiesVI}.  A machine-learning model
is trained on outputs of the semi-analytical simulation L-GALAXIES
\citep{henriques2015GalaxyFormationPlanck} to learn the statistical
connection between observable group/galaxy properties and the underlying
halo mass.
Unlike conventional abundance matching (AM), which assigns halo masses
primarily by ranking groups according to stellar mass or luminosity,
this method uses a broader set of observable properties, including
group richness, the stellar mass and colors of the central galaxy,
the total stellar mass and integrated colors of the group,
and the SFR and $r$-band luminosity-weighted stellar age
of the central galaxy,
to capture the complex dependence of halo mass on galaxy and group properties.
This mapping is then applied to SDSS groups with the
corresponding observational properties to infer halo masses for
individual galaxy groups.
This approach is motivated by independent observational evidence
for distinct stellar-to-halo mass relations (SHMRs) of star-forming
and quiescent central galaxies, obtained from galaxy--galaxy
weak-lensing measurements
\citep{mandelbaum2016StrongBimodalityHost}
and halo mass estimates for individual galaxies and groups
\citep[e.g.,][]{posti2021DynamicalEvidenceMorphologydependent},
as summarized by \citet{wang2025TestingGalaxyFormation}.
At fixed stellar mass, quiescent centrals typically reside in
more massive halos than their star-forming counterparts.
Interestingly, this observed difference is not reproduced by several
state-of-the-art hydrodynamical simulations of galaxy formation,
including Illustris, TNG, and EAGLE, but is successfully reproduced
by the semi-analytical model L-GALAXIES, which provides the training
data for the halo mass estimator
\citep{wang2025TestingGalaxyFormation}.
The improved halo mass estimates successfully recover the distinct
SHMRs of star-forming and quiescent central galaxies, as well as
the theoretical halo mass function.
The estimator achieves an in-model scatter of
$\sim 0.15$--$0.25$ dex in halo mass with negligible systematic bias,
outperforming the traditional abundance matching method
\citep{zhao2025HalosGalaxiesVI}.
The method also extends halo mass estimation to lower-mass systems
than are inaccessible to conventional abundance matching
\citep{yang2007GalaxyGroupsSDSS}.
Possible caveats associated with applying this estimator to central
pure disk galaxies are further discussed in
Sec.~\ref{sec:caveat}.

To characterize the local environment in which the galaxies reside, we
use the projected distance $D_5$ to the fifth-nearest galaxy (including
both central and satellite galaxies) that satisfies
$M_\mathrm{B,\,AB}\le -19.3-z$ within a cylinder of radial velocity
length $\pm 1000 \, \mathrm{km\,s^{-1}}$ around each galaxy under
investigation \citep{peng2010MassEnvironmentDrivers}. This is then
converted into a dimensionless overdensity $\log(1+\delta)$, where
$\delta=\frac{\rho - \langle \rho\rangle}{\langle \rho\rangle}$ and
$\rho \propto D_5^{-2}$.

For the galaxy structural information, we use the catalog in which each
galaxy is decomposed into a de Vaucouleurs bulge and an
exponential disk \citep{mendel2014CatalogBulgeDisk}. Specifically, we
define the bulge-to-total ratio as $B/T = M_\mathrm{B} / (M_\mathrm{B} +
M_\mathrm{D})$, where $M_\mathrm{B}$ and $M_\mathrm{D}$ represent the
stellar mass of the bulge and the disk, respectively, each determined by
fitting the spectral energy distribution to the decomposed flux of the
corresponding component in SDSS $ugriz$ bands
\citep{simard2011CATALOGBULGE+DISKDECOMPOSITIONS}. The stellar mass
ratio is used instead of the flux ratio because it is more physically
meaningful, although it might be subject to larger uncertainties.
In Appendix~\ref{sec:bt}, we present the distribution of the
bulge-to-total stellar mass ratio ($B/T$) for the central galaxies studied here, both
for the full sample and within stellar mass bins.

In addition to the $B/T$ ratio, we also examine the visual morphological
classification from the Galaxy Zoo 1 project
\citep{lintott2008GalaxyZooMorphologies, lintott2011GalaxyZoo1} to
remove outliers from the bulge--disk decompositions,
particularly merging or morphologically disturbed galaxies
that may otherwise be fitted as regular bulge--disk systems.
In this project,
volunteers are asked to classify the visual morphology of galaxies. For
each galaxy, the catalog provides the raw and debiased vote fractions
for each morphological category, including spiral, elliptical, and
merger.

Combining the catalogs mentioned above, and
imposing a lower stellar mass limit of
$M_* > 10^{9.5} \mathrm{M}_{\odot}$,
we obtain a final sample of $120,527$ central galaxies with all the
necessary data. Since the SDSS spectroscopic sample is magnitude-limited
and complete only for galaxies with $M_* \gtrsim 10^{10.4}
\mathrm{M}_{\odot}$ at $z = 0.085$, we weight our sample using the
$V_{\max}$ method \citep{schmidt1968SpaceDistributionLuminosity} to
account for galaxies with lower stellar masses. The $V_{\max}$ factor
--- the maximum comoving cosmic volume in which the galaxy could be
observed --- is calculated using the $k$-correction procedure for each
galaxy \citep{blanton2007KCorrectionsFilterTransformations}, and a
weight of $1/V_{\max}$ is assigned to each galaxy if $V_{\max}$ is
smaller than the survey volume between $0.02 < z < 0.085$. In this
paper, all statistics and results are $V_{\max}$-weighted. We do not
further correct for fiber collisions, because we only consider central
galaxies, for which the fiber collision effect would not be significant
\citep{lim2017GalaxyGroupsLowredshift}.
We have also repeated our analysis using a narrower redshift
range, $0.02 < z < 0.04$, and found that the main results remain
qualitatively unchanged, though with larger statistical uncertainties
due to the smaller sample size.

\subsection{Defining Pure Disk Galaxies}\label{sec:pdg}

In this paper, the disk and bulge components of a galaxy are defined as
the exponential part and the de Vaucouleurs excess of the galaxy's
stellar mass profile, inferred from the projected 2D observational
image. Ideally, pure disk galaxies should have no bulge
component. However, uncertainties arising from the limited resolution of
SDSS imaging data and the decomposition procedure must be considered
when defining pure disks. The uncertainty in the bulge-to-total mass
ratio from the decomposition \citep{mendel2014CatalogBulgeDisk} is
comparable to the $B/T$ value itself for low bulge-to-total ratios of
$B/T \lesssim 0.05$. More detailed decompositions that model other
central components such as bars and lenses
have found that the bulge ratio could be overestimated by a factor
of up to two for galaxies with low $B/T$ ratios, as bars and lenses might be
absorbed into the bulge component in simple bulge-disk decompositions
\citep{gadotti2008ImageDecompositionBarred,
weinzirl2009BulgeHighMassGalaxies, morselli2017BulgesDiscsLocal,
gao2017OptimalStrategyAccurate, gao2018CarnegieIrvineGalaxySurvey,
gao2019CarnegieIrvineGalaxySurvey}.
In this work, we use a
bulge-to-total stellar mass ratio of $B/T < 0.1$ to define pure disk
galaxies. This choice not only accounts for uncertainties from the
observation and decomposition, but also facilitates future comparisons
with other surveys and simulations.
Throughout this paper, the term ``pure disk galaxies''
is used as shorthand for this observationally selected population
of disk-dominated galaxies with at most weak fitted bulges.

To ensure the purity of our pure disk sample, we also require good
bulge-disk decompositions, i.e., the difference between $M_\mathrm{B} +
M_\mathrm{D}$ and $M_\mathrm{B+D}$ should be less than $1\sigma$
\citep[see section 5.3 in][]{mendel2014CatalogBulgeDisk}. Additionally,
we exclude galaxies with possible merger features, defined by a
merger-vote fraction $p_\mathrm{merger} > 40\%$
\citep{darg2010GalaxyZooFraction} in the Galaxy Zoo 1 project. The
additional criteria of good decomposition and non-merger status affect
only about 2\% of the pure disk sample and serve mainly to eliminate a
few outliers in the decomposition.

\begin{figure*}[htpb]
  \centering
  \includegraphics[width=\textwidth]{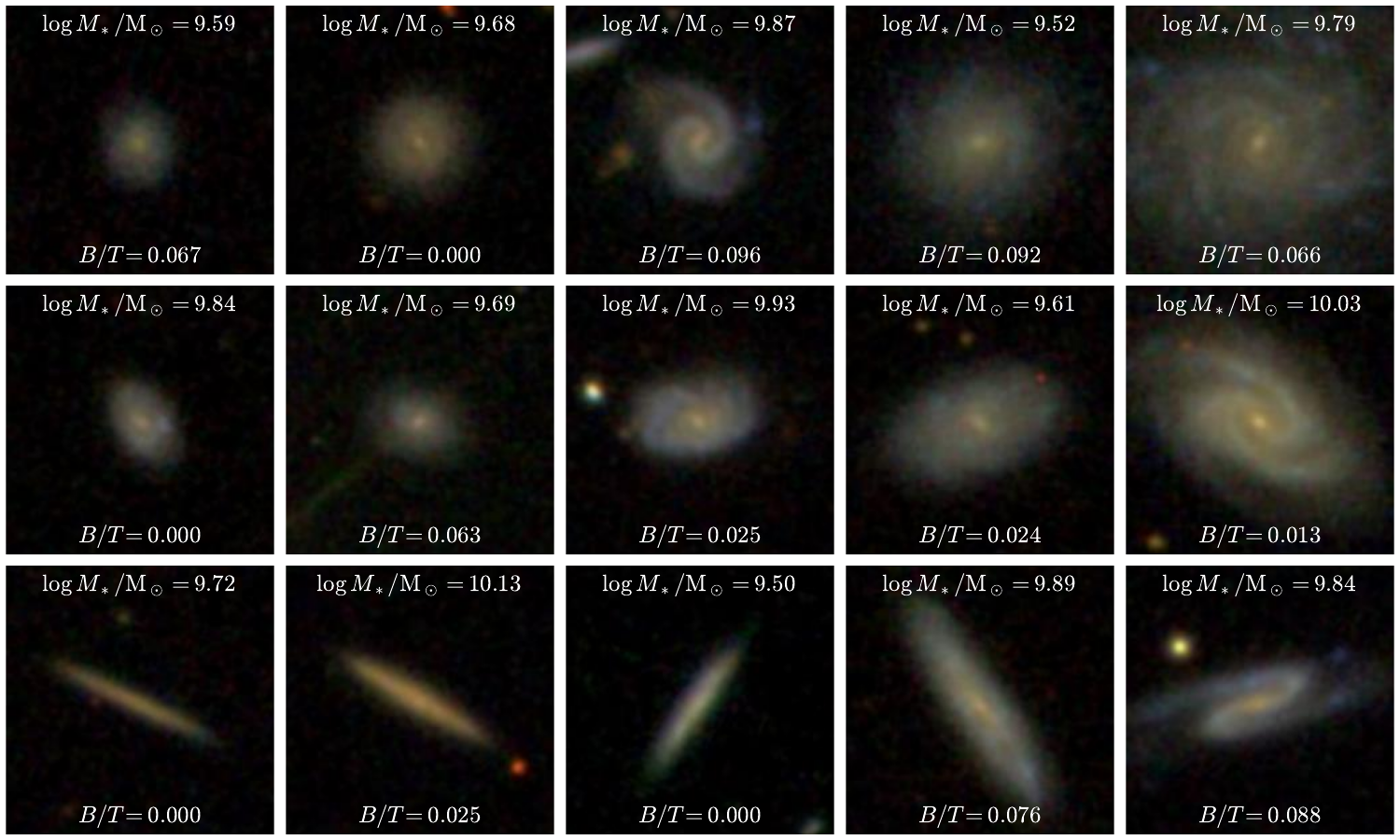}
  \caption{Examples of SDSS images of central pure disk
  galaxies. The three rows show
  galaxies with face-on (upper panels), intermediate (middle panels) and
  edge-on (lower panels) inclinations.
  Each image covers $\sim40\,\mathrm{arcsec}$ on a side. The annotated
  quantities are the stellar mass $M_*$, and
  bulge-to-total stellar mass ratio $B/T$ of the galaxy. Central pure
  disk galaxies are selected primarily by their low
  bulge-to-total ratio $B/T < 0.1$,
  which allows for weak central light concentrations,
  as seen in some of these examples.
  The sample is selected from SDSS DR7 central galaxies
  in the redshift range $0.02 < z < 0.085$ and with stellar masses
  $M_* > 10^{9.5} \mathrm{M}_{\odot}$.  }\label{fig:img}
\end{figure*}

Selected as described above, the final sample of central pure disk
galaxies contains $14,995$ galaxies, accounting for a
($V_{\max}$-weighted) fraction of $14.2\%$ out of $120,527$ central
galaxies in the comoving volume of $4.0 \times 10^{7}\,\mathrm{cMpc^3}$.
Figure~\ref{fig:img} presents SDSS image examples of selected central
pure disk galaxies at different inclinations.
Our visual inspection of several hundred randomly selected galaxies
further confirms that the sample is predominantly composed of
disk-dominated systems with weak central components.
We have also checked that inclinations do not
strongly affect the results presented in the following sections.

\subsection{Selection Robustness and Caveats}\label{sec:selection}

In defining pure disk galaxies above, our structural decomposition models
each galaxy as an exponential disk plus a de Vaucouleurs bulge with
fixed S\'ersic index ($n=4$). This model is commonly associated with a
classical bulge.  As stated in the Introduction, however, we do not
distinguish between classical bulges and pseudobulges in this work.
Observationally, the two bulge types are often distinguished using
structural and kinematic diagnostics, including the bulge S\'ersic index
\citep[e.g.][]{drory2007ConnectionBulgeProperties,
hu2024ResolvedPropertiesClassical}. The quality of the SDSS imaging
available for most galaxies in our sample is insufficient to constrain
the bulge profile reliably
\citep{simard2011CATALOGBULGE+DISKDECOMPOSITIONS}. Moreover, detailed
multicomponent decompositions of smaller samples of nearby galaxies,
which explicitly account for central structures such as bars and nuclear
rings, have shown that simple bulge-disk decompositions can produce
systematic biases in both the bulge-to-total ratio and the inferred
bulge S\'ersic index \citep{gao2017OptimalStrategyAccurate,
gao2018CarnegieIrvineGalaxySurvey, gao2019CarnegieIrvineGalaxySurvey}.
Such structures may also be partially absorbed into the fitted
bulge component. In the present work, the use of a simple two-component
decomposition is primarily motivated by the need to construct a large
statistical sample from SDSS, at the expense of detailed structural
modeling.  As a robustness check, in Appendix~\ref{sec:defs}, we repeat
our main analyses using a more flexible decomposition in which the bulge
S\'ersic index is allowed to vary freely, and obtain qualitatively
consistent results.

Our selection above yields a sample of disk-dominated galaxies
with relatively weak bulges. While the absolute bulge mass is also physically
important, as it better reflects the total amount of bulge-related
structure and the integrated effects of bulge formation, we focus on the
relative bulge prominence in this work. This allows us to assess the
\textit{relative} impact of bulge-related processes on the overall
galaxy, including its dynamics, star-formation activity, and other
properties. This is particularly important when comparing galaxies
across several decades in total mass.  In Appendix~\ref{sec:defs}, we
test our main results using selections of $B/T < 0.05$, $0.1$, and
$0.15$. Although the absolute number and fraction of pure disk galaxies
depend strongly on the $B/T$ selection threshold, the main physical
trends and implications of our results remain qualitatively consistent
across different $B/T$ cuts.
These results suggest that the main trends found in this
work extend to a broader population of disk-dominated galaxies
with weak central components. Genuinely bulgeless galaxies,
representing the extreme low-$B/T$ end of this population,
are expected to follow similar trends.

When eliminating outliers in the bulge-disk decomposition above, we
excluded galaxies with merger features using the Galaxy Zoo 1 visual
classifications. However, we do \textit{not} require pure disk galaxies
to be classified as ``spiral'' galaxies in Galaxy Zoo 1.  This is
because a significant fraction of pure disk galaxies selected using the
bulge-disk decomposition appear visually smooth and featureless at the
resolution of SDSS (see Fig.~\ref{fig:img}), giving many non-expert
volunteers the impression of elliptical galaxies.  As a result, the
votes for these galaxies are often inconsistent, and they are therefore
assigned the flag ``uncertain'' \citep[see][for details of assigning
flags]{lintott2011GalaxyZoo1}. In fact, galaxies flagged as
``uncertain'' make up as much as $77\%$ of the pure disk sample and
should not be excluded without additional physical justification.  By
contrast, galaxies flagged as ``elliptical'' --- those with $\gtrsim80\%$
agreement on an elliptical morphology --- account for only $0.2\%$ of the
pure disk sample and have negligible impact on the final results.
Moreover, visual inspection shows that many of them are still extended
and flattened, so we retain them in the pure disk sample.

In addition to the structural decompositions,
\citet{mendel2014CatalogBulgeDisk} also categorize galaxies into four
morphological types based on a set of logical filters on the relative
prominence of the bulge and disk components. In Appendix~\ref{sec:defs},
we tested using their
\textit{Type 2} galaxies as the definition of pure disk galaxies, which
are accordingly either genuine pure disks or those with weak
pseudobulges. The fraction of central pure disk galaxies is then
$14.1\%$, in good agreement with the $14.2\%$ obtained using the simple
$B/T$ cut. The two selections share an overlap of about $74\%$ pure
disks in common, and the results obtained in this paper remain
qualitatively consistent. This reassures us about our choice of $B/T <
0.1$.

We note that the bulge-to-total flux ratios in the $r$ and $g$ bands
from \citet{simard2011CATALOGBULGE+DISKDECOMPOSITIONS} are systematically
lower than the stellar mass ratios from
\citet{mendel2014CatalogBulgeDisk}, as also shown in
the Appendix of \citet{bluck2019WhatShapesGalaxy}.
This is because bulges (especially
the classical ones) typically contain older stellar populations
\citep[e.g.][]{gadotti2009StructuralPropertiesPseudobulges,
dutton2009OriginExponentialGalaxy,
sanchez-blazquez2014StellarPopulationGradients} and thus have larger
mass-to-light ratios in the optical bands
\citep[e.g.][]{bruzual2003StellarPopulationSynthesis}. Therefore, the
$B/T < 0.1$ cut is valid only for the stellar mass decomposition. A
comparable bulge-to-total flux ratio cut in a single optical band would
be lower than 0.1.  In the $r$-band, a typical threshold for selecting a
pure-disk sample is ${(B/T)}_r \sim 0.03$, which yields a sample with
properties and results in the following sections similar to those
obtained using a stellar-mass selection criterion of $B/T < 0.1$. The
results are shown in Appendix~\ref{sec:defs}.

We also note that, apart from the bulge-disk decomposition method used
here, the definition of pure disk galaxies varies between observations
and between observational and simulation works. Some studies use the
more historical Hubble Type $T \gtrsim 5$
\citep{karachentsev2019ReferenceSampleFaceon} for face-on galaxies or
apparent axial ratio (``ultra-flat galaxies'') for edge-on ones
\citep{karachentseva2016UltraflatGalaxiesSelected} to define pure disks.
The index in a single S\'ersic fit, $n \lesssim 1.5$, is also used as an
indicator of disk prominence \citep[e.g.][]{bell2008GalaxyBulgesTheir,
dutton2009OriginExponentialGalaxy,
grossi2018BulgelessGalaxiesCOSMOS}. Some works apply logical filters to
capture the profile characteristics of the bulge and disk components
\citep{allen2006MillenniumGalaxyCatalogue} and may obtain a pure disk
ratio as high as $\sim 1/3$ within a comparable stellar mass range to
ours \citep{cameron2009MillenniumGalaxyCatalogue}. Even within
bulge-disk decomposition methods and using the same set of SDSS images,
the scatter between different catalogs can be significant due to
variations in decomposition procedures
\citep{meert2015Catalogue2DPhotometric, cook2020XGASSRoleBulges}. In
simulations, on the other hand, bulges and disks are often defined using
the kinematic decomposition of stellar particles
\citep{rodriguez-gomez2016StellarMassAssembly,
du2019IdentifyingKinematicStructures,
liang2024ConnectionGalaxyMorphology}, which may lead to an
overestimation of the bulge fraction compared to photometric
decompositions in mock images
\citep{jang2023TranslatorsGalaxyMorphology}.
Therefore, there is no universally accepted or physically
unique boundary for defining pure disk galaxies. We adopt
$B/T < 0.1$ as a clear operational definition, and the robustness
tests above show that our main population-level trends are not
tied to this particular threshold.

\section{Results in SDSS}\label{sec:results}
\subsection{Central Pure Disks as Ordinary Star-forming Galaxies}\label{sec:sf}

\begin{figure}
  \centering
  \includegraphics[width=\columnwidth]{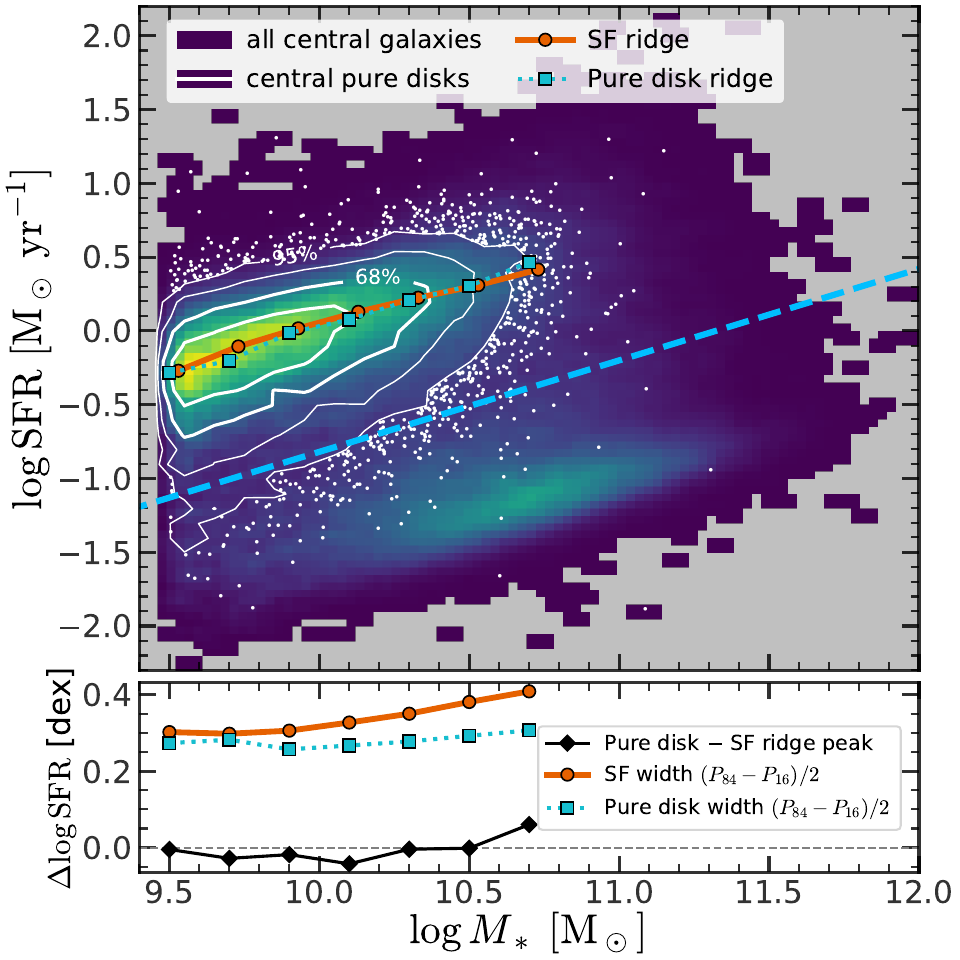}
  \caption{\textit{Upper panel:}
  The distribution of central pure disk galaxies (white contours and
  scatter points) is shown in comparison with all central galaxies
  (background color map) on the stellar mass-SFR plane. The white
  contours enclose $38\%$, $68\%$, $87\%$, and $95\%$ of the central pure disk
  galaxies, corresponding approximately to $0.5\sigma$, $1\sigma$,
  $1.5\sigma$, and $2\sigma$ levels of a Gaussian distribution, from
  innermost to outermost. Scatter points represent galaxies lying
  outside the $95\%$ contour.
  The ridge-line SFRs in stellar-mass bins are shown
  for star-forming central galaxies (orange solid line with
  circle markers) and central pure disk galaxies (cyan dotted
  line with square markers).
  Both histograms and contours use a bin
  size of $0.1$ dex in stellar mass and SFR\@. The blue dashed line denotes the
  separation between star-forming and passive galaxies, as defined by
  Eq.~\ref{eq:sfms}.
  \textit{Lower panel:} The difference between the
  ridge-line SFRs of central pure disk galaxies and star-forming
  central galaxies at fixed stellar mass is shown by the black
  solid line with diamond markers. The half-width of the
  $16$--$84$ percentile range of the SFR distribution in each
  stellar-mass bin is shown for both populations, using the same
  line styles and markers as in the upper panel.
  Only bins containing more than $30$ central pure disk galaxies
  are shown. Central pure disk galaxies are predominantly
  star-forming and align closely with the star-forming main sequence
  (SFMS).}\label{fig:sfms}
\end{figure}

We begin by asking whether central pure disk galaxies are unusual in
their present-day star formation activity. Figure~\ref{fig:sfms} shows
their distribution on the stellar-mass--star-formation-rate plane,
compared with the full population of central galaxies.
As indicated by the straight line in the figure,
we separate star-forming galaxies and passive
galaxies using the following relation:
\begin{equation}\label{eq:sfms}
  \log \left( \frac{\mathrm{SFR}}{\mathrm{M_{\odot}\ yr^{-1}}} \right)
  = 0.62 \log \left( \frac{M_*}{\mathrm{M_{\odot}}}\right) -7.02.
\end{equation}
Central galaxies above this line are classified as star-forming, while
those below are considered passive.
This division follows the conventional definition adopted by
\citet[][their Eq.~5 with $i=1$]{zhao2025HalosGalaxiesVI}, and is used
here to keep the star-forming/passive classification consistent with the
halo-mass measurements adopted in this work. We have checked that our
conclusions are insensitive to the exact choice of this dividing line.

The result in Fig.~\ref{fig:sfms} is strikingly simple: the vast
majority of central pure disks lie above the dividing line between
star-forming and passive galaxies, and only a small fraction ($\sim3\%$,
primarily at the low-mass end) fall below it. Moreover, their
distribution follows the star-forming main sequence (SFMS) closely, with
no obvious offset in either the ridge line
\citep{renzini2015ObjectiveDefinitionMain} or scatter.
This agreement is further quantified in
Fig.~\ref{fig:sfms}, where the ridge lines of central pure disk
galaxies and the general star-forming central population
differ by no more than $\pm 0.06$ dex in SFR at fixed
stellar mass. The SFR distribution of central pure disks is
slightly narrower, with a mean half-width of the
$16$--$84$ percentile range of $0.28$ dex, compared to
$0.34$ dex for the general star-forming central population.
In other words, central pure disks are overwhelmingly
star-forming systems and, despite their extreme morphology, they occupy
the same locus as ordinary star-forming central galaxies on the
$M_*$-SFR plane.

\begin{figure}
  \centering
  \includegraphics[width=\columnwidth]{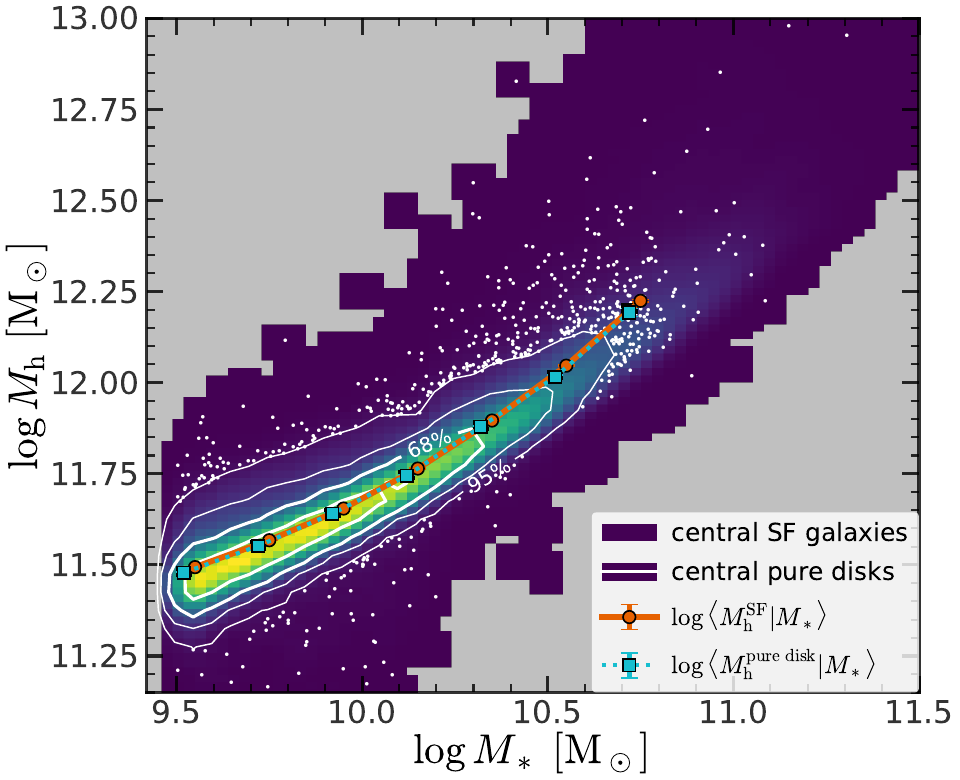}
  \caption{The stellar-to-halo mass relation (SHMR) of central pure disk
  galaxies, shown by the white contours and scatter points, is compared
  with that of star-forming central galaxies, shown by the background
  color map, following the style of Fig.~\ref{fig:sfms}. Stellar mass and
  halo mass are binned in intervals of $0.1$ dex. Lines show the mean
  halo mass in bins of stellar mass, with error bars indicating the
  $1\sigma$ uncertainty on the mean. The orange solid line with circle
  markers represents star-forming central galaxies, while the cyan
  dotted line with square markers represents central pure disk galaxies.
  Central pure disk galaxies follow the same SHMR trend as star-forming
  central galaxies in both the overall distribution and the mean
  relation.  Only stellar-mass bins containing more than $30$ central pure disk
  galaxies are shown.
  }\label{fig:shmr}
\end{figure}

We next examine
whether central pure disks, although normal on the SFMS, are
nevertheless unusual in how efficiently they convert their baryon
reservoir into stars.  Such efficiency can be quantified by comparing
the stellar mass of a galaxy with the mass of its host dark matter halo,
as the latter implicitly encodes the total baryon reservoir available
for star formation.  Previous studies have shown that the
stellar-to-halo mass relation (SHMR) differs between star-forming and
quenched galaxies \citep[e.g.,][]{mandelbaum2016StrongBimodalityHost,
man2019FundamentalRelationHalo}, as well as among galaxies of different
morphologies \citep{posti2019PeakStarFormation,
diteodoro2023DarkMatterHalos}.  Given that central pure disks are
predominantly star-forming, we compare them with the general population
of star-forming central galaxies on the SHMR plane. The improved halo
masses adopted here, as mentioned in Section~\ref{sec:sdss}, are
essential for this comparison, because they recover the distinct
stellar-to-halo mass relations for quenched and star-forming galaxies
seen in weak-lensing measurements.  The result of the SHMR comparison is
shown in Fig.~\ref{fig:shmr}.

In the figure, central pure disk galaxies are distributed closely
following the same tight
SHMR as ordinary star-forming central galaxies.  At a given halo mass,
comparison between the background color map and the white contours
reveals no systematic offset in stellar mass.  Thus, the baryon
conversion efficiency of central pure disks, despite their extreme
morphology, is still typical and exhibits no excess or deficiency. This
result is consistent with observational studies of nearby galaxies based
on rotation curve measurements \citep{posti2019PeakStarFormation,
diteodoro2023DarkMatterHalos,wang2025TestingGalaxyFormation}, which find
that disk galaxies follow the global SHMR in the low-mass regime ($M_*
\lesssim 10^{10.5} \mathrm{M}_{\odot}$ and $M_\mathrm{h} \lesssim
10^{12} \mathrm{M}_{\odot}$). At higher masses, some disk galaxies have
been found to deviate from the declining SHMR and even approach the
cosmological baryon fraction. However, as we will show in the following
section, central pure disk galaxies mostly occupy the lower-mass regime,
and are therefore not expected to deviate significantly from the global
SHMR as other disk galaxies. Indeed, we find no evidence that they have
unusually high baryon conversion efficiency.

In Fig.~\ref{fig:shmr}, we also show the mean halo mass in bins of
stellar mass for both central pure disk galaxies and star-forming
central galaxies. This comparison is motivated by galaxy-galaxy
weak-lensing observations, which measure the mean halo mass for galaxies
in a given stellar-mass bin
\citep[e.g.][]{mandelbaum2016StrongBimodalityHost,
zu2016MappingStellarContent,
zhang2024HaloMassobservableProxy}. Because the mean halo masses are
computed in linear units, they are weighted toward higher halo masses
and are therefore slightly higher than the median halo masses at fixed stellar
mass, as indicated by the centers of the contours and color map.
Nevertheless, the mean halo mass of central pure disk galaxies remains
very close to that of star-forming central galaxies, with no significant
offset across the full stellar-mass range.
The error bars represent bootstrap uncertainties on the
mean halo masses calculated from the estimated halo masses in
each stellar-mass bin. Owing to the large sample sizes, these
uncertainties are smaller than the markers. They quantify the
statistical precision of the sample means, rather than the
galaxy-to-galaxy scatter in halo mass, and do not account for
potential systematic uncertainties in the ML-based halo mass
estimates. Direct weak-lensing measurements would have additional
uncertainties associated with the signal-to-noise ratio of the
lensing signal. Nevertheless, the close agreement between the
two mean relations
suggests that future weak-lensing measurements of the mean halo
mass of pure disk galaxies will be consistent with the global
SHMR of star-forming central galaxies.

Taken together, Fig.~\ref{fig:sfms} and Fig.~\ref{fig:shmr} establish
the first key result of this paper: central pure disk galaxies are not a
separate mode of galaxy formation defined by unusual star formation or
unusually efficient baryon conversion.  Despite their extreme
morphology, they are ordinary members of the star-forming central
population.

\subsection{Halo-Mass and Stellar-to-Halo-Mass Constraints on Pure-Disk Survival}\label{sec:halo}

We now turn to the key question of this paper: under what conditions can central
pure disk galaxies survive to the present day? We focus on the role of
the dark matter halo, as it is the fundamental structure within which
galaxies form and evolve, and its properties, especially halo mass, are
expected to play a critical role in regulating the growth and evolution
of galaxies \citep{wechsler2018ConnectionGalaxiesTheir}.

\begin{figure}
  \centering
  \includegraphics[width=\columnwidth]{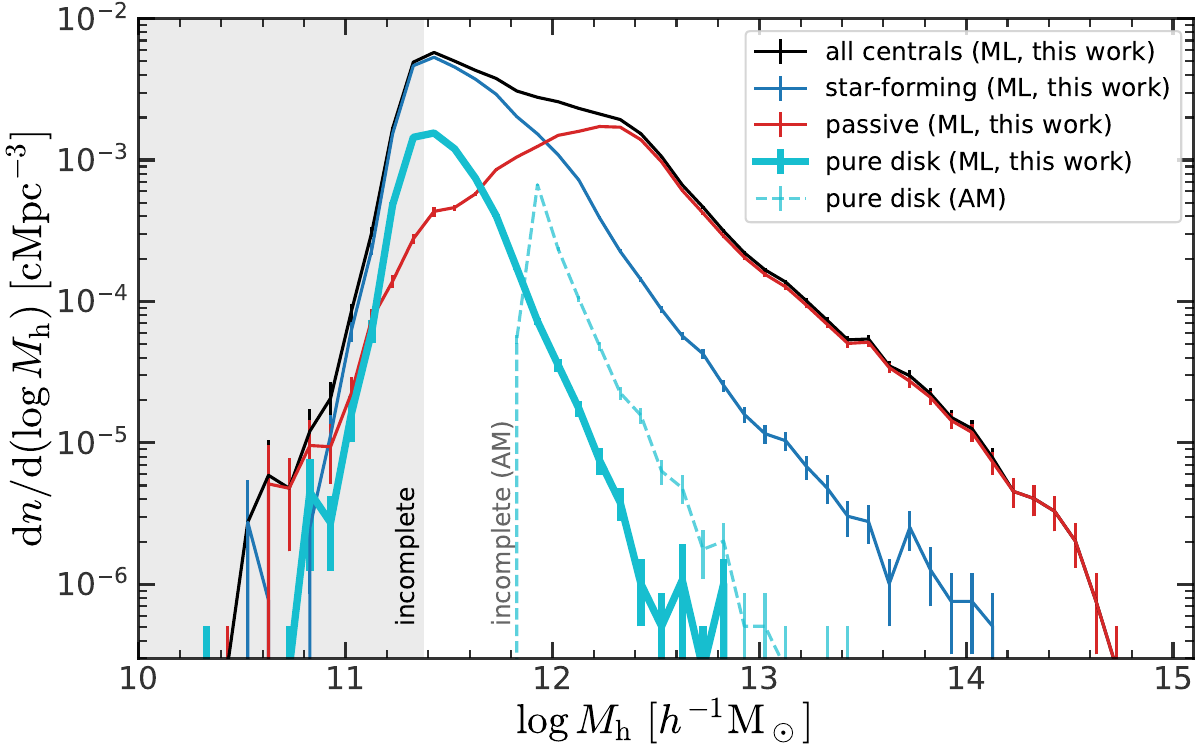}
  \caption{The dark matter halo mass function of central pure disk
  galaxies (cyan solid line) is compared to that of all central galaxies
  (black), star-forming central galaxies (blue) and passive central galaxies (red).
   For reference, the halo mass estimate from the abundance matching
   method for central pure disk galaxies is shown as a cyan dashed
   line. The shaded region on the left indicates the halo mass range where
   the galaxy group catalog is incomplete.
   Central pure disk galaxies exhibit a rapid decline in number at halo
   masses above $M_\mathrm{h} \gtrsim 10^{12.1} \mathrm{M}_{\odot}$
   (or equivalently $10^{11.93} h^{-1} \mathrm{M}_{\odot}$).
  }\label{fig:halo}
\end{figure}

The halo mass function describes the cosmic number density of dark
matter halos as a function of halo mass. In Fig.~\ref{fig:halo}, we
present the halo mass function for central pure disk galaxies, comparing
it with those of all central galaxies and star-forming central galaxies.
For completeness, the sample used for calculating the halo mass function
differs slightly from the main sample used in other sections. We only
require available data for halo mass, stellar mass, and SFR, and not
necessarily inclusion in all other catalogs. For the central pure disk
sample, we additionally require matches for the bulge-to-total mass
ratio and good decomposition. We then exclude those marked as mergers in
Galaxy Zoo 1, but keep those without matches in the Galaxy Zoo 1
catalog.  This approach is adopted because further matching
with the overdensity, bulge-to-total ratio, and
Galaxy Zoo 1 catalogs would reduce
the sample size of all central galaxies by $\sim 18\%$, and would affect the
absolute number density of the halo mass function.

In the figure, a strong feature immediately stands out: the number
density of central pure disks declines rapidly above $M_\mathrm{h}
\gtrsim 10^{12.1} \mathrm{M}_{\odot}$ (or equivalently $10^{11.93}
h^{-1} \mathrm{M}_{\odot}$). This is also close to the halo mass above
which star-forming central galaxies start to become less common than
passive central galaxies, as indicated by the intersection of the blue
and red lines in the figure. Above $M_\mathrm{h} \gtrsim 10^{13}
\mathrm{M}_{\odot}$, central pure disks are essentially absent within
the surveyed comoving volume of $4.0 \times 10^{7}\,\mathrm{cMpc^3}$.
Moreover, this high-mass decline is steeper than that of the general
population of star-forming central galaxies, indicating that central
pure disks are not simply a random subset of the latter.  Above the
characteristic halo mass, a few central pure disk galaxies can still be
found, but they constitute only the extreme tail of the distribution.
We note that the visual prominence of high-mass pure disk galaxies is
amplified by the logarithmic scale in comoving number density, which
covers several orders of magnitude.  In fact, central pure disk galaxies
residing in halos above $M_\mathrm{h} \sim 10^{12.1} \mathrm{M}_{\odot}$
constitute only about $2.2\%$ of the entire pure disk sample and can be
considered statistical outliers (see the linear version in
Appendix~\ref{sec:defs}).  This finding suggests that central pure disk
galaxies are either hard to form or easily destroyed in massive halos.

This upper halo-mass limit becomes much less clear if one uses the
traditional abundance-matching halo masses
\citep{yang2007GalaxyGroupsSDSS} instead.  The abundance matching halo
mass we use here for comparison is obtained by ranking the characteristic
stellar mass of the galaxy groups, and is rescaled to the Planck 2013
cosmology following the method outlined in section 4.1 of
\citet{yang2007GalaxyGroupsSDSS}.

As shown by the cyan dashed curve in Fig.~\ref{fig:halo}, the decline in
the abundance-matching--based halo mass function occurs at halo masses
about $0.25$ dex higher.  This discrepancy can be attributed to two main
factors. \textit{(i)} Central pure disk galaxies are predominantly
star-forming, whereas the traditional abundance-matching method
implicitly assumes a single stellar-to-halo mass relation for
star-forming and quenched galaxies. As a result, it tends to
overestimate the halo masses of star-forming central galaxies. In
contrast, the machine-learning--based method adopted here can naturally
learn population-dependent mappings between observable group properties
and halo mass, leading to more reliable halo-mass estimates for
star-forming central galaxies \citep{zhao2025HalosGalaxiesVI,
zhao2026DominantRoleDark, zhao2026NoDetectableOnehalo}.  \textit{(ii)} The abundance matching method
lacks reliability for small groups with $M_\mathrm{h} \lesssim 10^{11.8}
h^{-1}\mathrm{M}_{\odot}$ due to incompleteness limitations inherent to
the method \citep{yang2009GalaxyGroupsSDSS}, whereas
machine-learning--derived approaches can provide robust halo mass
estimates even in this incomplete regime.  These issues likely explain why the
upper halo mass limit for central pure disk galaxies has not been
clearly identified in previous studies using
abundance-matching halo masses.
A related transition in the mean $B/T$ of central galaxies
near $M_\mathrm{h} \sim 10^{12} \mathrm{M}_{\odot}$ was reported
by \citet{bluck2019WhatShapesGalaxy}, as discussed further in
Sec.~\ref{sec:dis}.

\begin{figure*}
  \centering
    \includegraphics[width=0.85\textwidth]{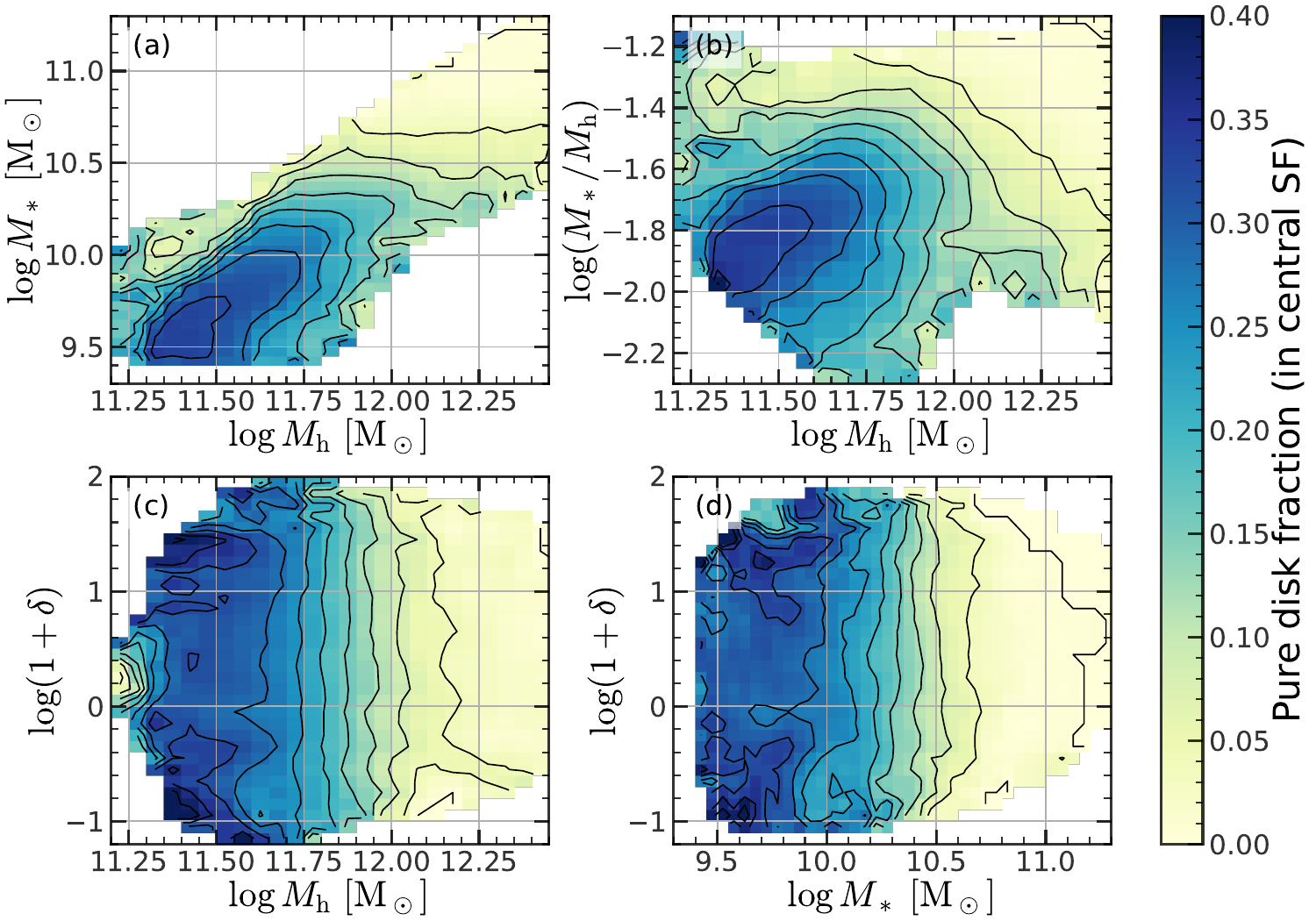}
    \caption{The survival of central pure disk galaxies as a
    function of mass and environment.  Colors indicate the fraction
    of central pure-disk galaxies among central star-forming galaxies,
    in bins of stellar mass ($M_*$), halo mass ($M_\mathrm{h}$),
    stellar-to-halo mass ratio ($M_*/M_\mathrm{h}$), and local
    overdensity ($\log(1+\delta)$), as labeled in each panel.
    Contour lines show constant fraction levels, increasing in steps
    of 0.04 between adjacent contours.  Stellar mass, halo mass, and
    stellar-to-halo mass ratio are binned using intervals of 0.1 dex,
    while overdensity is binned in intervals of 0.2 dex. Bins containing
    fewer than five star-forming central galaxies are excluded from the
    analysis and not shown. The fraction drops from $\sim 35\%$ at low
    masses to below $4\%$ at high masses of $\log (M_*/\mathrm{M}_{\odot}) \gtrsim
    10.6$ or $\log (M_\mathrm{h}/\mathrm{M}_{\odot}) \gtrsim 12.1$, as well as at
    high stellar-to-halo mass ratios of $\log(M_*/M_\mathrm{h}) \gtrsim -1.4$.
    At fixed stellar or halo mass, the fraction remains nearly
    independent of local overdensity.
    }\label{fig:pdg_cen_sf}
\end{figure*}

The halo-mass dependence is further reinforced when we examine the
fraction of central pure disks within the population of central
star-forming galaxies, as shown in panels (a) and (b) of
Fig.~\ref{fig:pdg_cen_sf}.  The fraction of central pure disk galaxies
shows clear dependence on both stellar mass and halo mass, and
consequently on the stellar-to-halo mass ratio. This fraction peaks at
low masses of $\log (M_*/\mathrm{M}_{\odot}) \sim 9.5$ or $\log
(M_\mathrm{h}/\mathrm{M}_{\odot}) \sim 11.3$, reaching approximately $35\%$ at its
maximum, and declines steadily with increasing stellar and halo mass.
The decreasing trend with stellar mass is consistent with previous
studies \citep{fisher2011DEMOGRAPHICSBULGETYPES}, which show that the
pure disk fraction would be even higher at masses below the completeness
limit of our sample.  Above $\log (M_*/\mathrm{M}_{\odot}) \gtrsim 10.6$ or $\log
(M_\mathrm{h}/\mathrm{M}_{\odot}) \gtrsim 12.1$, on the other hand, the fraction
falls below $4\%$.
Thus, even among galaxies that are still star-forming, pure disks become
very rare once either the stellar mass or the halo mass exceeds a
characteristic scale. This shows that the scarcity of pure disks at high
halo mass is not driven only by the growing abundance of passive
galaxies, but is already present within the star-forming central
population itself.

In panel (b) of Fig.~\ref{fig:pdg_cen_sf}, we show that, besides
the decreasing trend with halo mass, the fraction of central pure
disk galaxies also declines as a function of the stellar-to-halo
mass ratio $M_*/M_\mathrm{h}$. Apart from tracing the baryon
conversion efficiency discussed in Section~\ref{sec:sf}, this
ratio also reflects the global stability of the stellar disk. In
theoretical models of disks embedded in halos,
\citet{mo1998FormationGalacticDiscs} proposed that a stellar
disk becomes globally unstable when its mass fraction satisfies
$m_\mathrm{d} = M_\mathrm{d}/M_\mathrm{h} \gtrsim \lambda'$,
where $\lambda'$ is closely related to the halo spin parameter
$\lambda$ \citep[see, however,][for possible differences
between the spin of the halo and the disk]{jiang2019DarkmatterHaloSpin}.
A relatively massive, dynamically cold stellar disk is more
prone to bar formation and the subsequent development of
a central bulge, typically a pseudobulge. Conversely, a
dynamically hot component, such as a bulge or a massive dark
matter halo, can help stabilize the disk
\citep{ostriker1973NumericalStudyStability, binney2008GalacticDynamicsSecond}.
Since pure disks have very small bulge fractions, $M_*$ can be
used as an observational proxy for $M_\mathrm{d}$, making
$M_*/M_\mathrm{h}$ a practical indicator of disk stability.
Thus the observed decline in the pure
disk fraction with increasing stellar-to-halo mass ratio
can be naturally explained by this framework.
The stellar-to-halo mass ratio at which pure disks become rare,
$\log(M_*/M_\mathrm{h}) \sim -1.4$, is also very close to the typical halo
spin parameter, $\log(\lambda) \sim \log(0.04) \approx -1.4$
\citep[e.g.,][]{bullock2001UniversalAngularMomentum}.
This numerical similarity is suggestive of a connection with global disk stability,
consistent with the theoretical expectation of
\citet{mo1998FormationGalacticDiscs}, in which stellar disks with
$M_\mathrm{d}/M_\mathrm{h} \gtrsim \lambda$ are unstable against bar
formation and subsequent bulge growth.

In addition, theoretical models of
\citet{mo2023TwophaseModelGalaxy} suggest that thin disks can
form when the cold baryon fraction is
reduced below a level comparable to the halo spin parameter
$\lambda$. Our observational constraint based solely on the
stellar component, $M_*/M_\mathrm{h} \lesssim 0.04 \sim \lambda$,
is broadly consistent with this picture. Future studies incorporating direct
observations of the cold gas mass would provide more direct
observational support for this prediction, as the relevant
cold baryon fraction includes both stellar and cold gas
components.

Taken together, Fig.~\ref{fig:halo} and the upper panels of
Fig.~\ref{fig:pdg_cen_sf} establish the second key result of this paper.
Central pure disks are not merely ordinary star-forming galaxies viewed
through a morphological selection.  Their survival is strongly limited to
halos below a characteristic mass of $M_\mathrm{h} \sim 10^{12.1}
\mathrm{M}_{\odot}$, and to systems with sufficiently low stellar-to-halo mass
ratios. The dependence on stellar mass, as reported in previous studies,
is likely a consequence of the two dependencies outlined above.
In this sense, the survival of central pure disks is strongly
linked to the physical conditions set by their host
dark matter halos.

\subsection{Weak Environment Dependence of Central Pure Disk Survival}\label{sec:env}

Apart from galaxy masses, the local environment also plays a crucial
role in shaping galaxy formation, evolution
\citep{peng2010MassEnvironmentDrivers, peng2012MassEnvironmentDrivers},
and morphology \citep{dressler1980GalaxyMorphologyRich,
grossi2018BulgelessGalaxiesCOSMOS}. One may expect that the survival of
central pure disk galaxies might also depend on their environment, as
galaxies living in denser environments are more likely to experience
interactions and mergers, which can lead to bulge formation and the
destruction of disks.  We now examine whether the fraction of central
pure disk galaxies retains significant dependence on environment, once
galaxy mass is controlled for.

In panels (c) and (d) of Fig.~\ref{fig:pdg_cen_sf}, we show the fraction
of central pure disk galaxies within the population of central
star-forming galaxies as a function of local overdensity $\delta$, in
bins of halo mass and stellar mass, respectively.  Somewhat
surprisingly, the strongest dependence observed in these panels remains
on stellar and halo masses. At a fixed mass, the fraction of central
pure disk galaxies is nearly constant across most of the overdensity
range probed here.
Only a mild, somewhat noisy decrease in pure disk
fraction is seen in the densest environments ($\log(1+\delta) \gtrsim
1.5$), particularly at low stellar mass ($\log(M_*/\mathrm{M}_{\odot}) \lesssim
10.0$) or low halo mass ($\log(M_\mathrm{h}/\mathrm{M}_{\odot}) \lesssim 11.7$).
This may be due to limitations of the galaxy group identification
procedure, since low-mass
galaxies near massive halos could be influenced by environmental effects
while still being identified as central galaxies by the group finder
\citep{peng2012MassEnvironmentDrivers, wang2023DissectTwohaloGalactic}.
We therefore do not regard the weak drop in the highest-density bins as
strong evidence for an intrinsic environmental effect on pure-disk
survival.

For moderate environments, the overdensity of $\log(1+\delta) \lesssim
1.5$ implies a typical projected galaxy surface density of $\log (\Sigma
/ \mathrm{Mpc^{-2}}) \lesssim 0.4$ when considering neighbour galaxies with $M_*\gtrsim 10^{10}
\mathrm{M}_{\odot}$ \citep[e.g.][]{baldry2006GalaxyBimodalityStellar,
wang2023DissectTwohaloGalactic}.
Observationally, the effect of such densities on morphological
transition is found to be weak, once the masses are controlled for
\citep{bamford2009GalaxyZooDependence}.  Most importantly, our selection
of central galaxies already minimizes the influence of the environment
\citep{peng2012MassEnvironmentDrivers}. In addition,
after comparing pure disks with the star-forming population, part of
the environmental dependence associated with quenching has already been
removed \citep{peng2010MassEnvironmentDrivers}.

It is also noteworthy that, in our sample, $96.5\%$ of central pure disk
galaxies reside in halos with richness $N=1$, i.e., ``singletons'' with
no detected satellites above the selection limits of the SDSS
spectroscopic survey. This high singleton fraction is largely expected,
because pure disks preferentially inhabit relatively low-mass halos, as
shown above, and low-mass halos are themselves more likely to be
identified as singletons. For comparison, if we select halos using a
simple halo-mass cut of $M_\mathrm{h}<10^{12.1}M_\odot$, $95.2\%$ of
these low-mass halos have richness $N=1$, very similar to the singleton
fraction of the pure disk sample. Therefore, the high incidence of
singletons among central pure disks appears to mainly reflect their low
halo masses, rather than an additional preference for extreme isolation
at fixed halo mass. At the same time, the absence of detected satellites
in the SDSS group catalog does not necessarily imply the absence of
lower-mass companions, since fainter satellites may fall below the SDSS
spectroscopic selection limit. Thus, this result should be interpreted
within the selection limits of the group catalog: central pure disk
galaxies are commonly identified as singletons, but they are not
necessarily more isolated than other galaxies in the same halo-mass
range.

We therefore regard the weak residual environment dependence as the third
key result of this paper. For central galaxies, at fixed stellar mass and
halo mass, the survival of pure disks depends only weakly on
local environment compared to the fiducial star-forming population.


\section{Discussion}\label{sec:dis}

\subsection{The Abundance of Central Pure Disk Galaxies}\label{sec:discussion_abundance}

As stated in the results above, the abundance of central pure disk
galaxies is neither exceptionally high nor negligible.  Under our
fiducial definition of $B/T<0.1$, central pure disk galaxies account for
$14.2\%$ of all central galaxies with $M_*>10^{9.5},\mathrm{M_\odot}$,
and their incidence decreases rapidly toward higher stellar and halo
masses. Massive central pure disks are therefore genuine but rare
systems, rather than a dominant outcome of galaxy formation.

At the same time, the observed abundance of low-$B/T$ central galaxies
demonstrate that a prominent stellar bulge
cannot be a universal prerequisite for the formation and survival of
galactic disks, at least in the low-mass regime. This finding places an
important observational constraint on models linking disk formation to
the development of a centrally concentrated potential
\citep{hopkins2023WhatCausesFormation,semenov2024FormationGalacticDisks}.
In these models, a centrally concentrated gravitational potential
promotes disk formation and smooth star formation. Our observation of a
substantial population of pure disk galaxies shows that galactic disks
can nevertheless form and survive in the absence of a prominent stellar
bulge. Because the relevant potential in these models is determined by
the total mass profile, the required central concentration could instead
be supplied by a highly concentrated and cuspy dark matter distribution, an overmassive
supermassive black hole, or compact star clusters. Our findings
nevertheless disfavor the stronger interpretation that a substantial
stellar bulge is universally required. Distinguishing among these
possibilities will require spatially resolved measurements of the inner
dynamical mass profiles of pure disk galaxies.

\subsection{Why Are Central Pure Disks Rarely Quenched?}

It is noteworthy that central pure disk galaxies are rarely quenched,
consistent with previous findings that galaxies with weak or
absent bulges are predominantly star-forming, based on selections using
single-S\'ersic indices \citep{bell2008GalaxyBulgesTheir,
bell2012WhatTurnsGalaxies}, central stellar-mass surface density
\citep{mishra2019ConnectingGalaxyStructure,
luo2020StructuralStellarpopulationProperties}, or bulge-to-total ratios
\citep{bluck2014BulgeMassKing}. This behavior is physically intuitive:
their disk-dominated structure suggests a history with fewer
recent major mergers and minimal integrated AGN feedback
\citep{bluck2014BulgeMassKing, piotrowska2022QuenchingStarFormation},
both of which are commonly considered important mechanisms driving the
quenching of star formation.  Without a prominent bulge, they are
less susceptible to morphological quenching
\citep{martig2009MorphologicalQuenchingStar}.  Furthermore, as central
galaxies, they are less vulnerable to environmental quenching
mechanisms, which primarily affect satellite galaxies.  Thus, a
disk-dominated structure implies that the major quenching
pathways known to operate in central galaxies should be weak or absent.

While the finding above agrees with intuition, its converse is also
noteworthy: the rarity of quenched central galaxies with
only weak bulges suggests that quenching mechanisms in central
galaxies are closely linked to the presence of a prominent bulge.
Examining bulgeless galaxies is therefore instructive for
understanding the role of bulges in galaxy quenching.  Indeed, most of
the passive disk galaxies in the present-day Universe and at higher
redshifts are found to host significant bulge components
\citep{masters2010GalaxyZooPassive, bundy2010RiseFallPassive}.  The
close connection between disk-dominated structure and star formation is
also seen at higher redshift, where massive star-forming galaxies
generally have lower bulge-to-total ratios and more prominent disk
features than quiescent systems
\citep[e.g.,][]{wuyts2011GalaxyStructureMode,
davari2017DetectionProminentStellar}.

Apart from the bulge-related quenching mechanisms, the characteristic halo mass
of $M_\mathrm{h} \lesssim 10^{12.1} \mathrm{M}_{\odot}$ also provides some
hints on the star-forming nature of central pure disk galaxies.  This
halo mass scale is close to the critical halo mass suggested by
theoretical models, above which the accretion of gas onto galaxies is
expected to be shock-heated to the virial temperature, shutting down the
supply of cold gas and thus suppressing star formation
\citep{birnboim2003VirialShocksGalactic, dekel2006GalaxyBimodalityDue}. Living in halos below this
critical mass, central pure disk galaxies are expected to sustain a
steady supply of cold gas and maintain their star formation activity.
Using the same halo mass measurement as in this work,
\citet{zhao2026DominantRoleDark} find in observations that
halo mass plays a dominant role in regulating star formation and
quenching, and the significance of AGN feedback (indicated by proxies
of supermassive black hole mass such as the central velocity dispersion,
gravitational potential or bulge mass) is primarily manifested in
galaxies above this characteristic halo mass.
With both halo-driven and bulge-related quenching pathways
expected to be inefficient, central pure disk galaxies are naturally
expected to be star-forming.

That a purely structural selection naturally reproduces the SFMS
also highlights the deep connection between morphology and star formation.
As extreme examples of disk-dominated systems, central pure disk
galaxies exhibit star formation rates that are neither suppressed nor
elevated relative to the average star-forming population.  This finding
is consistent with previous studies showing that, within a given stellar
mass bin, galaxies located at the core of the SFMS tend to have the
lowest average bulge-to-total mass ratios or S\'ersic indices.
Conversely, galaxies located either above or below the main sequence
typically exhibit higher structural parameters
\citep{wuyts2011GalaxyStructureMode, morselli2017BulgesDiscsLocal}.
This might reflect the relationship between the burstiness of star
formation and the presence of more prominent bulges, possibly driven by
external interactions, compaction events, or instability-driven radial
gas inflows \citep{dekel2014WetDiscContraction,
tacchella2016ConfinementStarformingGalaxies,
genzel2023EvidenceLargescaleRapid}.

\subsection{Why Are Central Pure Disks Rare in Massive Halos?}

Another intriguing finding of this work is shown in panel (b) of
Fig.~\ref{fig:pdg_cen_sf}, which reveals that the survival of central
pure disk galaxies is influenced by two key factors: the mass of the
host dark matter halo and the stellar-to-halo mass ratio. The latter
reflects the global stability of the disk against internal
instabilities, while the former sets the background and environment in
which pure disk galaxies form and evolve. The stellar mass dependence for
pure disk galaxies, as found in previous studies
\citep[e.g.][]{dutton2009OriginExponentialGalaxy,
fisher2011DEMOGRAPHICSBULGETYPES}, is likely a consequence of both
factors.

Related results have been reported by
\citet{bluck2019WhatShapesGalaxy}, who found that the mean $B/T$ of
central galaxies increases strongly with halo mass, crossing $B/T = 0.5$
near $M_* \sim 2 \times 10^{10} \mathrm{M}_{\odot}$ or $M_\mathrm{h}
\sim 10^{12} \mathrm{M}_{\odot}$.  These characteristic mass scales are
comparable to those identified here for the survival of central pure
disk galaxies.  However, it has remained unclear whether this general
trend extends to the extreme low-$B/T$ population, particularly given
suggestions that pure disk galaxies may require special formation
mechanisms to explain their existence and abundance
\citep[e.g.][]{kormendy2010BulgelessGiantGalaxies,
peebles2020HistoryPresentSituation}.  Our results demonstrate that
central pure disk galaxies \textit{do} become increasingly rare with
halo mass, following the broader trend of increasing bulge prominence in
massive halos.  This suggests that their halo-mass dependence can be
understood within the general framework of galaxy morphological
evolution, without requiring distinct formation mechanisms.  Similarly,
\citet{mishra2019ConnectingGalaxyStructure} found that galaxies hosting
pseudobulges preferentially reside in low-mass halos, and that their
fraction depends only weakly on local environment once halo mass is
controlled for.  The similarities with our findings suggest that pure
disk galaxies and pseudobulge-hosting galaxies may share common
formation and survival histories, as both populations generally lack
prominent dynamically hot central bulges.

The key question then arises: Why is there a rapid decline in the
survival of central pure disk galaxies at a halo mass of $M_\mathrm{h}
\sim 10^{12.1} \mathrm{M}_{\odot}$? A likely cause is mergers, which are known to
play a crucial role in bulge formation
\citep{toomre1977MergersConsequences,
barnes1992TransformationsGalaxiesMergers,
steinmetz2002HierarchicalOriginGalaxy}. Simulations show that major
merger remnants can also retain a disky structure, provided favorable
initial conditions—such as a high gas fraction
\citep{robertson2006MergerdrivenScenarioCosmological} or appropriate
orbital configurations \citep{zeng2021FormationMassiveDisc}—are met.
However, major merger remnants typically have significant bulges, and pure
disks rarely survive.

Cosmological dark-matter-only simulations show that, while recent
mergers are more frequent in more massive halos than in less massive
ones, the merger statistics are largely self-similar in halo mass, with
no strong transition around the scale of $M_\mathrm{h} \sim 10^{12.1}
\mathrm{M}_{\odot}$ \citep{stewart2008MergerHistoriesGalaxy,
fakhouri2010MergerRatesMass}.  Thus, baryonic physics must play a
critical role, if mergers are indeed the main driver of the
morphological transition.  One key is how major and minor mergers are
defined in terms of mass ratio. A redshift-zero merger with a given
\textit{halo mass} ratio, say $\sim 1\colon 10$, would correspond to a
\textit{stellar mass} ratio of $\sim 1\colon3$, for progenitors in halos
more massive than $10^{12} \mathrm{M}_{\odot}$; whereas for less massive halos,
the stellar mass ratios of $\sim 1\colon10$ would correspond to halo
mass ratios of $\sim 1\colon3$.  This is due to the steeper slope in the
stellar-to-halo mass relation below this characteristic halo mass scale
and the shallower slope above it
\citep[e.g.][]{behroozi2013AverageStarFormation}. Therefore, even if the
halo merger rates are self-similar across halo masses, central galaxies
in more massive halos are more likely to experience more major mergers
in terms of stellar mass ratio, and often gas-poor ones, than those in
less massive halos \citep{maller2008HaloMergersGalaxy,
stewart2009GasrichMergersLCDM}.

This simple yet powerful argument may help explain the morphological
transition of galaxies
\citep[e.g.][]{kauffmann2003DependenceStarFormation}, as well as the
increasing fraction of stars with ex-situ origins
\citep{behroozi2013AverageStarFormation,
moster2013GalacticStarFormation} above this halo mass scale. Thus,
central galaxies in less massive halos are indeed more likely to have
experienced fewer major mergers, allowing them to survive as pure disks
and grow primarily through smoother accretion and minor mergers. The
smoother accretion histories also help maintain these pure disk galaxies
at the heart of the star-forming main sequence (SFMS), avoiding the
compaction events that would otherwise drive galaxies above or below the
main sequence \citep{dekel2014WetDiscContraction,
tacchella2016ConfinementStarformingGalaxies}.

Besides the merger origin of bulges, more internal bulge formation
channels in a cosmological context have also been proposed. In the early
universe, halos undergo frequent mergers and violent, rapid accretion
\citep{zhao2003GrowthStructureDark, wang2024CharacterizingAssemblyDark}, leading to the formation of a
disordered set of stars that eventually become dynamically hot bulges
\citep{dekel2014WetDiscContraction, mo2023TwophaseModelGalaxy}. This is
followed by a smooth accretion phase in halos, during which gas settles
in an ordered manner, forming stellar disks around the bulges. This
scenario is supported by simulations \citep[e.g.][]{yu2023BornThisWay},
observations of high-redshift prolate galaxies
\citep[e.g.][]{wang2024KinematicNatureApparent}, and archaeological
studies of the Milky Way \citep[e.g.][]{eggen1962EvidenceMotionsOld,
chandra2024ThreephaseEvolutionMilky}. In this context, the low-mass
nature of central pure disk galaxies in the present-day Universe may be
explained by their origins in lower-density peaks of the cosmic initial
conditions: The encompassing halos were not massive enough at higher
redshift to support significant star formation, and remained
below the critical mass for shock heating throughout their history
\citep{birnboim2003VirialShocksGalactic, dekel2006GalaxyBimodalityDue, dekel2009ColdStreamsEarly},
eventually staying below the halo mass where baryonic conversion
efficiency peaks \citep{behroozi2013LackEvolutionGalaxy,
wechsler2018ConnectionGalaxiesTheir}. As a result, these galaxies missed
the ``golden age'' of bulge growth and have retained sufficient cold gas
to continue forming stars to the present day.

Another interesting aspect of the dependence on halo mass is that it may not
simply mark where pure disks are more likely to be perturbed, but also
where they are less able to recover. A galaxy hosting a bulge at earlier
times, either externally or internally, can in principle
evolve into a disk-dominated state, as long as it can keep accreting cold
gas in a smooth manner and rebuild a disk around the bulge
\citep{steinmetz2002HierarchicalOriginGalaxy,
peng2020DiscGrowthQuenching}. When the disk becomes large
enough to dominate the galaxy stellar mass, such a galaxy can be
identified as a pure disk under the operational definition of $B/T <
0.1$ adopted in this paper. Under this disk rebuilding scenario,
galaxies living in halos less massive than $M_\mathrm{h} \sim 10^{12.1} \mathrm{M}_{\odot}$
can maintain cold gas accretion \citep{dekel2006GalaxyBimodalityDue},
allowing them to regrow their disks and become disk-dominated over time.
Once the halo grows beyond the characteristic scale,
on the other hand, disk rebuilding becomes more difficult.

In semi-analytical models of galaxy formation, similar strong
dependences on halo mass $M_\mathrm{h} \sim 10^{12} \mathrm{M}_{\odot}$
in the existence of central pure disk galaxies have been reported
\citep{fontanot2011OtherSideBulge}, though their stellar mass transition
occurs at a higher value of $M_* \sim 10^{11} \mathrm{M}_{\odot}$ than
the $M_* \sim 10^{10.6} \mathrm{M}_{\odot}$ found in this work. This
discrepancy may partly arise from the different cosmological parameters
adopted therein (WMAP3), which have a much smaller $\sigma_8$ and thus a
different SHMR\@.  Additionally, the treatment of bulge formation in
semi-analytical models is often oversimplified
\citep{kannan2015DiscsBulgesEffect}, with the morphological
transition as a function of mass largely attributed to
AGN feedback-induced quenching
\citep{croton2006ManyLivesActive}, and may not capture the
full complexity of bulge formation processes.
Indeed, \citet{bluck2019WhatShapesGalaxy} found that
L-GALAXIES predicts fewer bulge-dominated galaxies than
observed in SDSS.

\subsection{Possible caveats in halo mass estimation}\label{sec:caveat}

Several of our main results rely on the
machine-learning--based halo mass estimates of
\citet{zhao2025HalosGalaxiesVI}, which successfully reproduce the
distinct SHMRs of star-forming and passive central galaxies measured
from galaxy--galaxy weak lensing.  While this provides an important
observational validation of the estimator at the population level, its
applicability to the specific subpopulation of central pure disk
galaxies deserves further consideration. We discuss the relevant issues
below.

As shown in Sec.~\ref{sec:env}, $96.5\%$ of central pure disk
galaxies are identified as singletons in the SDSS group catalog. For
these systems, the halo mass estimator relies primarily on the
properties of the central galaxies, as the group properties provide
little additional information.  A similar situation occurs for the
``incomplete'' sample defined by \citet{zhao2025HalosGalaxiesVI}, for
which only central-galaxy properties are used as input features.  Their
tests show that the estimator maintains good performance for this
incomplete sample, with an in-model scatter of $\sim 0.1$--$0.2$ dex at
low halo masses, comparable to that of the ``complete'' sample, and with
negligible systematic bias. These results indicate that the lack of
satellite information does not substantially compromise the halo mass
estimation for the low-mass systems that dominate our pure disk sample.

Another important aspect of the halo mass estimator is that
galaxy morphology and size are not included among its input features.
This is, however, also advantageous for the present study because
prescriptions for bulge and disk formation in semi-analytical models
involve simplifying assumptions and may not accurately capture the
complexity of bulge formation processes.  Including morphology as an
input could therefore introduce additional model dependence, which is
particularly undesirable when our goal is to investigate the
relationship between galaxy morphology and halo mass.

Nevertheless, the absence of morphology among the input
features raises a potential concern regarding the similarity between the
SHMRs of central pure disk galaxies and other star-forming centrals
shown in Fig.~\ref{fig:shmr}.  If the estimator assigns similar halo
masses to galaxies with similar stellar masses and other observable
properties, a genuine morphology-dependent difference in halo mass could
be underestimated. To illustrate this possibility, consider an extreme
scenario in which the pure disk fraction among star-forming central
galaxies depends only on stellar mass and is independent of all other
input features at fixed stellar mass. In this case, pure disk galaxies
would effectively constitute a random subsample of star-forming centrals
in each stellar-mass bin, and the two populations would necessarily have
identical distributions of estimated halo mass. This would reproduce the
agreement of their SHMRs in Fig.~\ref{fig:shmr}. However, it would also
predict that the pure disk fraction is independent of estimated halo
mass at fixed stellar mass, since the estimated halo mass is determined
by the same set of input features.  This prediction is clearly
inconsistent with our results in panel (a) of Fig.~\ref{fig:pdg_cen_sf},
where the pure disk fraction declines strongly with halo mass even at
fixed stellar mass.

This demonstrates that the observed halo-mass dependence of
the pure disk fraction contains information beyond stellar mass and is
not simply imposed by the estimator.  Although morphology is not
explicitly included, other input features may indirectly encode
information related to morphological evolution. For example, galaxy
colors and stellar ages trace star-formation histories, which may differ
between pure disk galaxies and the general star-forming population.
Therefore, the combination of a strong dependence of pure disk fraction
on halo mass at fixed stellar mass (Fig.~\ref{fig:pdg_cen_sf}) and the
close agreement of their mean SHMRs (Fig.~\ref{fig:shmr}) is not a
trivial consequence of the estimator, but provides meaningful
observational constraints on the relationship between galaxy morphology
and halo mass.

The remaining limitation is the dependence of the halo mass
estimates on the correlations between galaxy properties and halo mass
learned from the L-GALAXIES semi-analytical model. If these correlations
differ from those in the real Universe, particularly for specific
morphological populations or different halo assembly histories,
systematic differences in their halo masses may not be fully recovered.
An independent observational test would be to compare the mean halo
masses of central pure disk galaxies and other star-forming centrals
through stacked galaxy--galaxy weak-lensing measurements in matched
stellar-mass bins, following the comparison illustrated in
Fig.~\ref{fig:shmr}. Such measurements would directly test the inferred
agreement of their SHMRs without relying on the same
galaxy-property-based estimator.  We leave this important test for
future studies.

\section{Conclusions}\label{sec:con}

Pure disk galaxies are structurally simple systems that lack a
significant bulge component. Their morphology suggests that processes
capable of producing substantial bulge growth --- such as recent major
mergers, sufficiently disruptive minor mergers, and strong internal
instabilities --- have played only limited roles in their recent
evolution. Processes commonly associated with bulge and central
black hole growth, including integrated AGN feedback, are also expected
to be comparatively weak.  These galaxies therefore serve as useful
laboratories for testing theoretical models and provide a comparatively
clean sample for studying disk growth, star formation, and halo assembly
in the absence of prominent bulge-building processes.  At the same time,
the existence and abundance of pure disk galaxies pose a long-standing
challenge to galaxy formation theory.  Using imaging and spectroscopic
data from SDSS, together with derived properties of stellar mass, dark
matter halo mass, and local environment, we statistically investigate
the fundamental characteristics of central pure disk galaxies in the
present-day Universe. Our analysis reveals several key findings:
\begin{itemize}
  \item Central pure disk galaxies, selected by an operational choice of
    bulge-to-total stellar
    mass ratio $B/T < 0.1$, make up about $14.2\%$ of the total
    central galaxies in the stellar mass range of $M_* > 10^{9.5}
    \mathrm{M}_{\odot}$.
  \item Central pure disk galaxies are star-forming galaxies with very
    few quenched outliers (only about $3\%$), consistent
    with previous findings. They lie naturally on the
    star-forming main sequence (Fig.~\ref{fig:sfms}), and follow
    the same stellar-to-halo mass relation as general star-forming central
    galaxies (Fig.~\ref{fig:shmr}). This suggests that they represent a
    normal population of star-forming galaxies.
  \item These galaxies predominantly reside in halos with masses below
    $M_\mathrm{h} \sim 10^{12.1} \mathrm{M}_{\odot}$ (Fig.~\ref{fig:halo}).
    The fraction of central
    pure disk galaxies among all central star-forming galaxies shows
    strong dependencies on halo mass, stellar mass and stellar-to-halo mass
    ratio.  It reaches a peak of about $35\%$ at low masses and
    declines toward higher masses, falling below $4\%$ above
    $M_\mathrm{h} \gtrsim 10^{12.1} \mathrm{M}_{\odot}$, $M_* \gtrsim 10^{10.6}
    \mathrm{M}_{\odot}$, or $\log(M_*/M_\mathrm{h}) \sim -1.4$
    (Fig.~\ref{fig:pdg_cen_sf} (a), (b)).
  \item When controlling for stellar and halo mass,
    the survival of central pure disk galaxies
    seems almost independent of the local environment
    (Fig.~\ref{fig:pdg_cen_sf} (c), (d)).
\end{itemize}

In summary, we suggest that central pure disk galaxies are structurally
extreme but otherwise normal central star-forming galaxies. They do not
show unusual star-formation efficiencies compared to the general
star-forming population.  The survival of central pure disk galaxies
is primarily determined by their halo masses and stellar-to-halo mass
ratios, which, in turn, reflect their formation histories and internal
stability. They can survive in various environments without being
significantly affected by external perturbations. Central pure disk
galaxies do not require unusual mechanisms to form and survive. Instead,
they represent the tail end of the broader population of central
star-forming galaxies.

The study of pure disk galaxies in this paper focuses on statistically
significant samples in the low-redshift universe. Still, it is important
to note that for smaller samples and individual cases, outliers to the
general trends do exist. These include pure disk galaxies with low
star formation activity \citep{xu2021GiantCentralRed}, higher stellar masses
\citep{luo2020WhatHasQuenched}, and potentially overmassive or active
central black holes \citep[][]{simmons2013GalaxyZooBulgeless,
bohn2020DiscoveryHiddenBroadline}. Some of the differences in these
outliers may stem from the inclusion of satellite galaxies in their
samples, which are more susceptible to environmental effects.
Nevertheless, it is interesting to examine, case by case, how these
outliers break the general trends observed in this work, though this is
beyond the scope of the current paper.

Pure disk galaxies are also found at higher redshifts
\citep{bell2012WhatTurnsGalaxies} and are, in fact, more abundant at
these redshifts, dominating the cosmic star formation budget at $z
\lesssim 1$ \citep{bizzocchi2014BulgelessGalaxiesIntermediate,
grossi2018BulgelessGalaxiesCOSMOS}. A recent discovery of a massive,
bulgeless disk at the core of a protocluster at $z \sim 3$
\citep{wang2024GiantDiskGalaxy} shows that more massive pure disks can
exist at much earlier cosmic epochs. However, simulations suggest that
such galaxies are typically destroyed by mergers and evolve into massive
ellipticals in clusters by $z = 0$
\citep{jiang2025FormationEnvironmentalContext}. This suggests that pure
disks at high- and low- redshift are fundamentally different populations,
shaped by distinct formation pathways. Massive pure disk galaxies at
high redshift may require rather dense environments to ensure sufficient
gas supply and thus star formation. However,
this dense environment may eventually lead to the destruction of the
disk through frequent interactions and mergers. Thus, the mass limits of
central pure disks at redshift zero do not contradict the existence of
even more massive pure disks at higher redshifts.

This work is a statistical study utilizing the rich value-added catalogs
available for the SDSS survey. However, the limitations in resolution
and depth of the survey make it difficult to distinguish pseudobulges
from classical bulges \citep{simard2011CATALOGBULGE+DISKDECOMPOSITIONS}
or to determine whether galaxies with weak central components
are genuinely bulgeless. Pure disks may also host higher-order features,
including lopsidedness, asymmetries
\citep[e.g.][]{yesuf2021WhatImportantMorphological}, bars or lenses
\citep[e.g.][]{gao2017OptimalStrategyAccurate,
gao2018CarnegieIrvineGalaxySurvey, gao2019CarnegieIrvineGalaxySurvey},
and spiral arms of varying strength and pattern
\citep[e.g.][]{yu2021SpiralStructureBoosts, yu2022StrongSpiralArms,
yu2022EDGECALIFASurveyRole}, all of which can influence dynamical
stability, gas transport, and star formation.  Upcoming surveys, such as
the China Space Station Survey Telescope (CSST)
\citep{collaboration2026IntroductionChineseSpace} and the Legacy Survey
of Space and Time (LSST) \citep{ivezic2019GalaxyFormationEvolution},
will provide higher-resolution imaging and vastly larger samples,
enabling deeper studies into the formation and evolution of these
structurally distinct galaxies.

\begin{acknowledgments}
  We thank the anonymous referee for constructive comments
  that helped improve the manuscript.
Y.P. acknowledges support from the National Natural Science Foundation
of China (NSFC) under grant Nos. 12125301, 12192220, and 12192222, and
from the New Cornerstone Science Foundation through the XPLORER PRIZE\@.
H.F. acknowledges support at Fudan University from the Shanghai Super
  Post-doctoral Excellence Program grant No. 2024008 and from the
  National Natural Science Foundation of China (NSFC) RFIS grant No.
  W2533002.
J.D. acknowledges the support of National Science Foundation of China
  (NSFC) grant Nos. 12303010.

This work is extensively supported by the High-performance Computing Platform of Peking University, China.
\end{acknowledgments}

\appendix

\section{The Distribution of Bulge Ratios}\label{sec:bt}

\begin{figure}[htpb]
  \centering
  \includegraphics[width=0.48\textwidth]{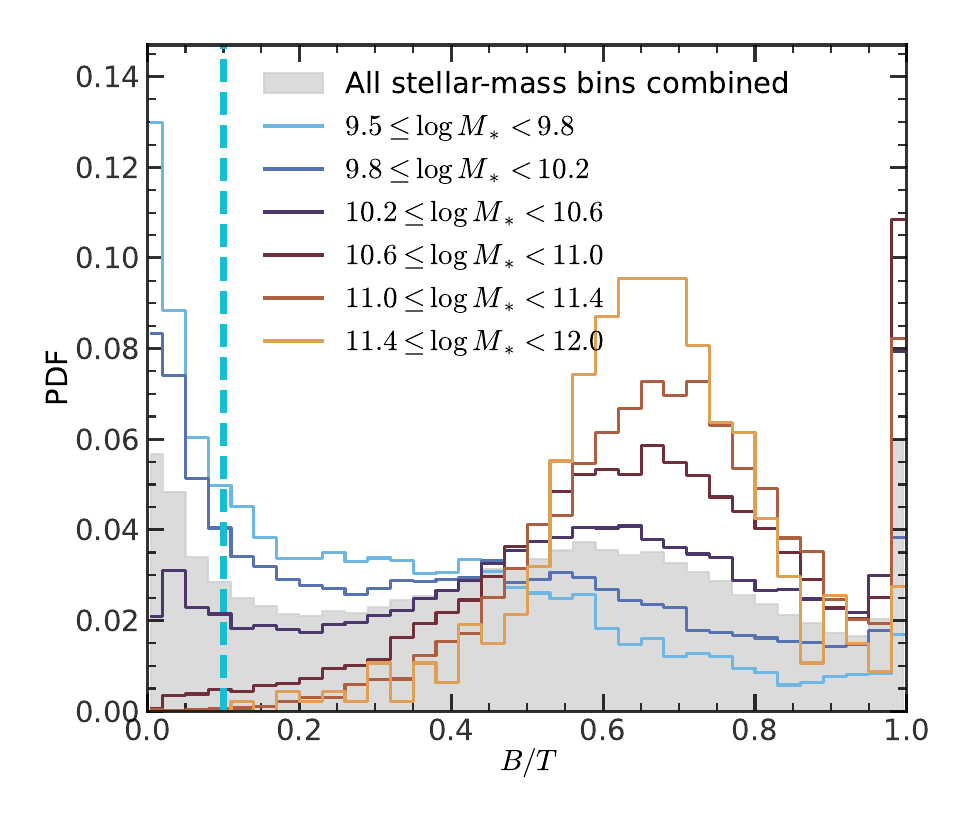}
  \caption{Distribution of the bulge-to-total stellar mass ratio $B/T$
  for central galaxies in the SDSS sample. The gray shaded histogram
  shows the combined distribution for all stellar-mass bins, while
  colored lines correspond to individual stellar mass bins as labeled.
  The vertical dashed line highlights the threshold $B/T = 0.1$ used to
  define pure disk galaxies. Lower-mass galaxies tend to be more
  disk-dominated, whereas higher-mass galaxies typically host more
  prominent bulges.}\label{fig:bt_hist}
\end{figure}

In this Appendix, we show the distribution of the bulge-to-total stellar
mass ratio $B/T$ for central galaxies, both for the full sample and
separated into stellar mass bins (Fig.~\ref{fig:bt_hist}). The
distribution is broad and relatively smooth. The trend across stellar mass bins is clear:
lower-mass galaxies are predominantly disk-dominated, while higher-mass
galaxies show increasingly prominent bulges.
Pure disk galaxies occupy the low-$B/T$ tail of the distribution,
indicating they are part of a continuum of disk-dominated systems
rather than a separate class.

\section{Testing different definitions of pure disk galaxies}\label{sec:defs}

In this Appendix, we test the robustness of our results to alternative
definitions of pure disk galaxies. In the main analysis, pure disk
galaxies are selected using a bulge-to-total stellar mass ratio of
${(B/T)}_m<0.1$. Other definitions have also been adopted in the
literature, including criteria based on the total S\'ersic index of the
galaxy, the bulge-to-total light ratio, or decompositions in which the
bulge S\'ersic index is allowed to vary. We apply several such
definitions to our sample and examine whether the two main conclusions
of this work remain unchanged: central pure disk galaxies become
increasingly rare with increasing halo mass, and their abundance
declines sharply above a characteristic halo mass of $M_\mathrm{
h}\sim10^{12.1}\,\mathrm{M_\odot}$.

\begin{figure}
\centering
\includegraphics[width=0.9\textwidth]{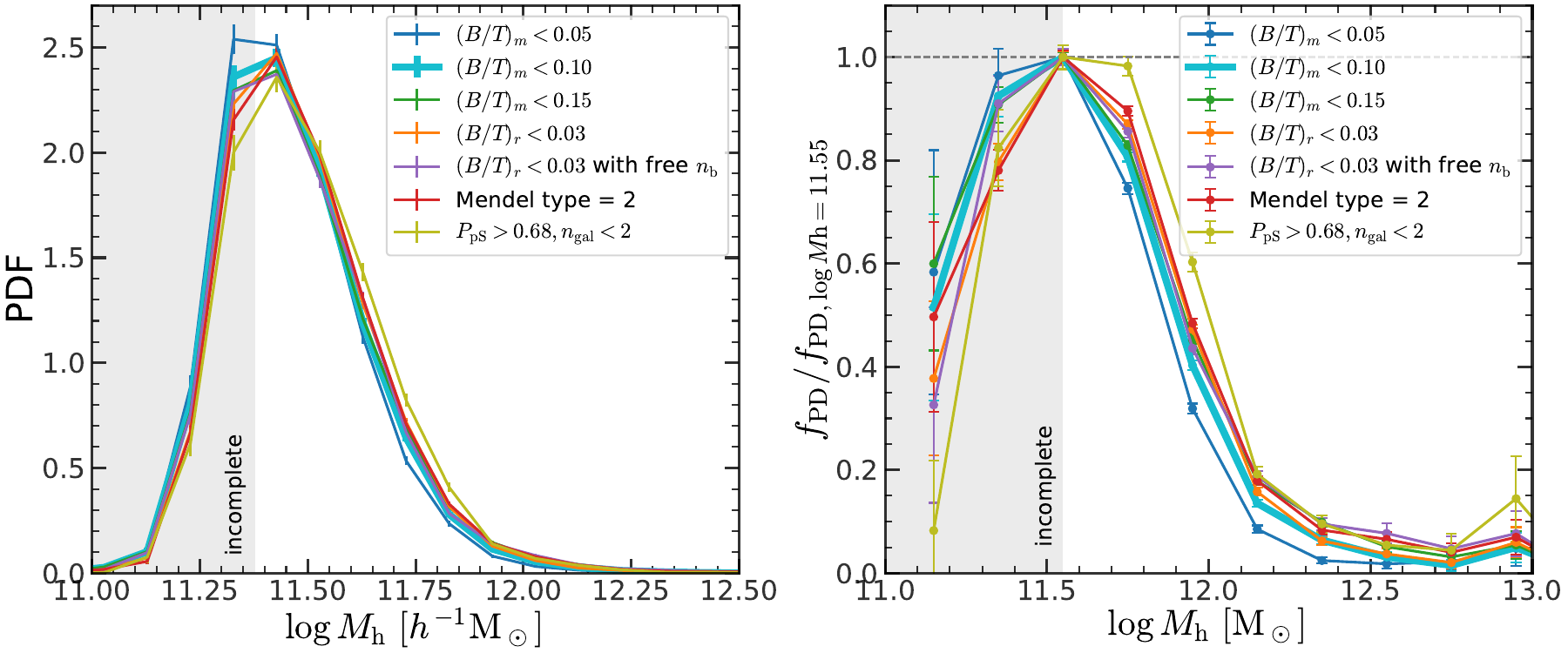}
\caption{Robustness of the halo-mass dependence of central pure disk
  galaxies to alternative selection criteria. The different colors
  correspond to the definitions listed in the text. \textit{Left:}
  normalized probability density functions of halo mass for the central
  pure disk samples.  \textit{Right:} fraction of pure disk galaxies
  among central star-forming galaxies as a function of halo mass,
  normalized by the corresponding fraction at $\log(M_\mathrm{
  h}/\mathrm{M_\odot})=11.55$. The horizontal dashed line indicates the
  normalization level. Error bars show the statistical uncertainties in
  each halo-mass bin. The gray shaded regions indicate the halo-mass
  range in which the galaxy group sample is incomplete. Despite
  differences in the absolute pure disk fractions, all definitions show
  a similar decline toward high halo mass, with pure disk galaxies
  becoming rare above $M_\mathrm{h}\sim10^{12.1}\,\mathrm{M_\odot}$ (or
  equivalently $M_\mathrm{h} \sim 10^{11.93} h^{-1}
  \mathrm{M}_{\odot}$).}\label{fig:bt_cut_test}
\end{figure}

Figure~\ref{fig:bt_cut_test} compares the halo mass distributions and
halo mass dependence of the pure disk fraction obtained using the
different selections. The left panel shows the normalized probability
density function of halo mass for central pure disk galaxies. This
representation is a linear complement to the halo mass function shown in
Fig.~\ref{fig:halo}, while removing differences in the absolute
abundance produced by the different selection criteria. The right panel
shows the fraction of pure disk galaxies among central star-forming
galaxies as a function of halo mass. For each definition, the fraction
is normalized by its value at $\log(M_\mathrm{h}/\mathrm{M_\odot})=11.55$,
near the halo mass completeness limit of the sample.

The absolute abundance of pure disk galaxies depends strongly on the
adopted definition. For example, a lower $B/T$ threshold gives a
stricter selection and therefore a smaller pure disk sample, whereas a
higher threshold produces a larger sample. By normalizing both the
halo-mass distributions and the pure disk fractions,
Fig.~\ref{fig:bt_cut_test} emphasizes their relative variation with halo
mass and allows the shapes of the different relations to be compared
directly.

We consider the following definitions of pure disk galaxies:

\begin{itemize}[nosep,leftmargin=*]
  \item ${(B/T)}_m<0.05$: A stricter selection based on the
  bulge-to-total stellar mass ratio from
    \citet{mendel2014CatalogBulgeDisk}. This criterion yields a pure
    disk fraction of $9.4\%$ among all central galaxies.
  \item ${(B/T)}_m<0.10$: The fiducial criterion adopted in the
  main analysis. This criterion yields a pure disk fraction of $14.2\%$ among all central galaxies.
\item ${(B/T)}_m<0.15$: A more relaxed selection based on the
  bulge-to-total stellar mass ratio from
    \citet{mendel2014CatalogBulgeDisk}. This criterion yields a pure
    disk fraction of $17.9\%$ among all central galaxies.
  \item ${(B/T)}_r<0.03$: A selection based on the $r$-band
  bulge-to-total light ratio from a decomposition in which the bulge is
    fixed to a de Vaucouleurs profile with S\'ersic index $n_{\rm b}=4$
    \citep{simard2011CATALOGBULGE+DISKDECOMPOSITIONS}. As discussed in
    Sec.~\ref{sec:selection}, this threshold produces a sample broadly
    comparable to that selected using the fiducial stellar mass
    criterion. It yields a pure disk fraction of $16.2\%$ among all central galaxies.
  \item ${(B/T)}_r<0.03$ with free $n_{\rm b}$: A selection based
  on the $r$-band bulge-to-total light ratio from a decomposition in
    which the bulge S\'ersic index is allowed to vary freely
    \citep{simard2011CATALOGBULGE+DISKDECOMPOSITIONS}. This model
    provides greater flexibility in describing the bulge profile and
    other central structural components. It yields a pure disk fraction
    of $9.6\%$ among all central galaxies.
\item Mendel \textit{Type 2}: Galaxies for which the
  exponential component dominates the surface brightness profile at all
    radii, or for which no de Vaucouleurs component is fitted, following
    the definition of \citet{mendel2014CatalogBulgeDisk}. This criterion
    yields a pure disk fraction of $14.1\%$ among all central galaxies.
\item $n_{\rm gal}<2$ with a single-S\'ersic preference: A
  selection based on the total S\'ersic index of the galaxy from
    \citet{simard2011CATALOGBULGE+DISKDECOMPOSITIONS}. We additionally
    require the model-comparison criterion $P_{\rm pS}>0.68$, such that
    the single-S\'ersic model is preferred over the bulge-disk
    decomposition. This criterion yields a pure disk fraction of $5.4\%$ among all central galaxies.
\end{itemize}

Despite the substantial variation in the absolute number and fraction of
selected pure disk galaxies, the halo-mass dependence remains
qualitatively unchanged. All definitions produce broadly similar
halo-mass distributions and show a pronounced decline in the pure disk
fraction toward high halo mass. In particular, central pure disk
galaxies become rare above $M_\mathrm{h}\sim10^{12.1}\,\mathrm{M_\odot}$.
The consistency across selections based on stellar-mass decompositions,
light-based decompositions, freely varying bulge profiles, and total
S\'ersic indices indicates that the main conclusions are not driven by
the specific fiducial definition of pure disk galaxies.
More generally, these results indicate that the main
halo-mass trends extend to a broader population of disk-dominated
galaxies with weak central components. Genuinely bulgeless galaxies,
representing the extreme low-$B/T$ end of this population, are
expected to follow similar trends.

\bibliographystyle{aasjournal}
\bibliography{main_cited}

\end{document}